\documentclass[a4paper,11pt]{article}
\usepackage[T1]{fontenc}
\usepackage[margin=2.25cm]{geometry}
\usepackage{amsmath,amssymb,booktabs,tabularx,longtable,graphicx,microtype}
\usepackage[numbers,sort&compress]{natbib}
\usepackage[hidelinks]{hyperref}
\providecommand{\doi}[1]{doi: \href{https://doi.org/#1}{\nolinkurl{#1}}}
\title{Benchmarking Charge-Aware Neuroevolution Potentials for Reactive Molecular Dynamics at Graphite--Electrolyte Interfaces}
\author{Daniil S. Alekseev$^{1,2,*}$, Ilya V. Chepkasov$^{1,2}$, Alexander G. Kvashnin$^2$,\\
Alexey S. Galushko$^1$, Viktor S. Baidyshev$^{1,2}$, Mikhail N. Khrizanforov$^1$,\\
Vladimir Ya. Lee$^1$, Valentine P. Ananikov$^1$\\[6pt]
\small $^1$Zelinsky Institute of Organic Chemistry, Russian Academy of Sciences, Moscow, Russia\\
\small $^2$Skolkovo Institute of Science and Technology, Bolshoy Boulevard 30, bld.~1, 121205 Moscow, Russia\\
\small $^*$Corresponding author: \texttt{Daniil.Alekseev@skoltech.ru}}
\date{}

\begin{document}
\maketitle

\begin{abstract}
Modeling early solid--electrolyte interphase formation on graphite requires interatomic potentials that suppress unphysical charge leakage across the electrolyte while capturing electron transfer and bond-breaking energetics at lithiated interfaces. Building on qNEP's long-range electrostatics in GPUMD, we implemented GPU-accelerated global and split-charge equilibration (QEq and SQE)
for the neuroevolution potential (NEP) in GPUMD, at 6--37 times the cost of
short-range NEP at 4380 atoms (8.8 and 55~ms/step for learned QEq and SQE) and
tested up to 35\,040 atoms. A 30~ns simulation with tabulated NEP--QEq sampled primary ethyl methyl carbonate cleavage and secondary H transfer between fragments, yet on 28 common reaction paths the trajectory potential underestimated 25 sampled energy maxima against PBE-D3 (mean absolute error 1.51~eV). Fixed-geometry controls isolate three distinct demands on charge models: as guaranteed by construction, split-charge equilibration preserved the net charge of disconnected ethylene carbonate under a 0 to 6~V source change while retaining dipolar polarization; during ring opening at two LiC$_6$ contacts, all tested NEP--QEq and NEP--SQE fits still predicted much smaller charge changes than DDEC6; and prescribing neutral and reduced regional states avoided the large overshoot of global QEq on contacts excluded from the targeted fit, but predicted near-zero ring-opening energies and still missed the PBE-D3 ordering. Together, these benchmarks separate blocking field-driven leakage from recovering interfacial electron transfer and charge-state energetics---the bottlenecks that must be resolved to move from sampling reaction cascades to predicting interfacial reactivity.
\end{abstract}

\section{Introduction}

The formation of the solid electrolyte interphase (SEI) on graphite involves a network of electrochemical and chemical reactions~\cite{spotte2022,abdelgaid2026networks}. Electrolyte reduction can follow competing pathways~\cite{tasaki2005solvent,leung2013ec}, and the resulting intermediates can decompose further or react with other electrolyte components~\cite{spotte2023lipf6}. In mixed carbonate electrolytes, the local solvation environment and coordination to Li$^+$ affect which molecules are reduced~\cite{hou2021carbonates}. The first decomposition reactions thus determine which species are available to react next. To understand the early SEI, we need to follow those products after they form.

Ab initio molecular dynamics (AIMD) has resolved individual decomposition events at graphitic edges~\cite{leung2010}. Machine-learned interatomic potentials (MLIPs) now make it possible to follow the evolution of graphite and alkali-metal interfaces, tracing sequences of reactions and reaching the hundred-nanosecond scale~\cite{tang2026lithiation,shah2026sei,takenaka2026sei,liu2026qnep}. At these scales, an error in an early decomposition step can change the intermediates that feed the rest of the network. The resulting chemistry depends on the accuracy of the individual reaction paths, which standard energy and force errors only partly capture~\cite{zhao2025transition}.

The electrostatic energy couples a solvent molecule to atoms outside its local environment. The charge on the molecule can also respond to changes beyond that environment. The qNEP extension of the neuroevolution potential (NEP) evaluates long-range electrostatics with charges predicted from local descriptors~\cite{fan2026qnep}. A variational charge solve lets these charges respond to more distant changes by determining them jointly for the whole system~\cite{ghasemi2015cent,ko2021fourth}. We use this type of solve with the electrostatics infrastructure of qNEP in GPUMD. DP-QEq provides a precedent for using a variational charge model at a metal--electrolyte interface to capture lithium dendrite formation~\cite{hu2025dpqeq}.
Global charge equilibration (QEq) imposes a common chemical potential and can therefore give fractional charges to electronically disconnected molecules~\cite{rappe1991qeq}. This behavior can persist when the QEq parameters are learned~\cite{vondrak2025limits}. Split-charge equilibration (SQE) limits redistribution to the edges of a transfer graph, and redoxSQE adds discrete ionization states~\cite{nistor2006sqe,dapp2013redox}. Constraints on fragment charges can also change the predicted response of an electrode--electrolyte interface, even at the same learned parameters~\cite{peeketi2026fragment}. A reactive interface places two demands on these constraints. They have to suppress charge leakage between separated molecules and still allow an electron to pass from the electrode to a reacting carbonate. That transfer has an energy cost, which affects whether the reaction occurs.

At fixed coordinates, the equilibrium charges locate the minimum of the charge energy. Its curvature controls the response to a field and can be poorly determined by a fit to equilibrium charges alone~\cite{verstraelen2011parameters}. For electrolyte reduction, the change in electronic state also changes the energy along the bond-breaking path. The message-passing network with iterative charge equilibration (MPNICE) feeds the self-consistent charges back into the atomic features, so that the predicted short-range energy depends on the charge state~\cite{weber2025mpnice}. Wei et al.\ fitted MPNICE to reduced and unreduced electrolytes in solution and found that, in their initial model, an excess electron could still spread over several ethylene carbonate (EC) molecules~\cite{wei2026reduction}. At a graphite interface, changes in group charges show where the model places the transferred charge and which region supplies it. Energies on those same geometries show how well the model describes the bond-breaking path. The energy difference between two prescribed charge states at fixed geometry gives a separate measure of the cost of moving the charge.

Here we combine NEP in GPUMD with global QEq using tabulated electronegativities and hardnesses~\cite{fan2021nep,fan2022gpumd}. We train the short-range potential against PBE-D3 energies and forces using active learning~\cite{podryabinkin2017al,wang2026nepmaker}. In a 30~ns reactive trajectory of this interface, ethyl methyl carbonate (EMC) exhibits the largest fractional loss of intact molecules. PBE-D3 gives higher sampled energy maxima than the production tabulated NEP--QEq for the EMC cleavage and for most of the other benchmark paths. This discrepancy motivates a comparison of NEP and MACE against PBE-D3 on common reaction geometries~\cite{batatia2025foundation,levine2025omol}. To investigate the role of the charge model in these discrepancies, we implement and evaluate machine-learned QEq and SQE, examining charge redistribution between reacting carbonates and their donor regions. Region-constrained QEq extends the comparison to the energies of prescribed neutral and reduced states on the same atomic geometries. Together, these comparisons separate three demands on charge-aware electrochemical potentials---blocking field-driven leakage, recovering interfacial transfer amplitude, and ordering competing charge states---and identify the hypotheses that remain to be tested.

\section{Methods}

\subsection{Charge-aware NEP and GPU implementation}

We add a stationary charge energy to the local NEP energy $E_{\mathrm{NEP}}(\mathbf R)$ \cite{fan2021nep,rappe1991qeq}. At fixed nuclear coordinates, global charge equilibration (QEq) minimizes
\begin{equation}
 U_{\rm QEq}(q)=\chi^\mathsf{T}q+\tfrac12 q^\mathsf{T}Aq
             -(\Phi^{(q)})^\mathsf{T}q,
 \qquad \mathbf 1^\mathsf{T}q=Q_{\rm tot}.
 \label{eq:global-qeq}
\end{equation}
Here $q$ is the atomic charge vector, $\Phi^{(q)}$ the imposed offsets, and $A=\operatorname{diag}(J)+K$. The matrix $K$ includes the Coulomb self energy of Gaussian charges. The separate diagonal $J$ describes atomic hardness.

\begin{figure}[!htbp]
\centering
\includegraphics[width=\textwidth]{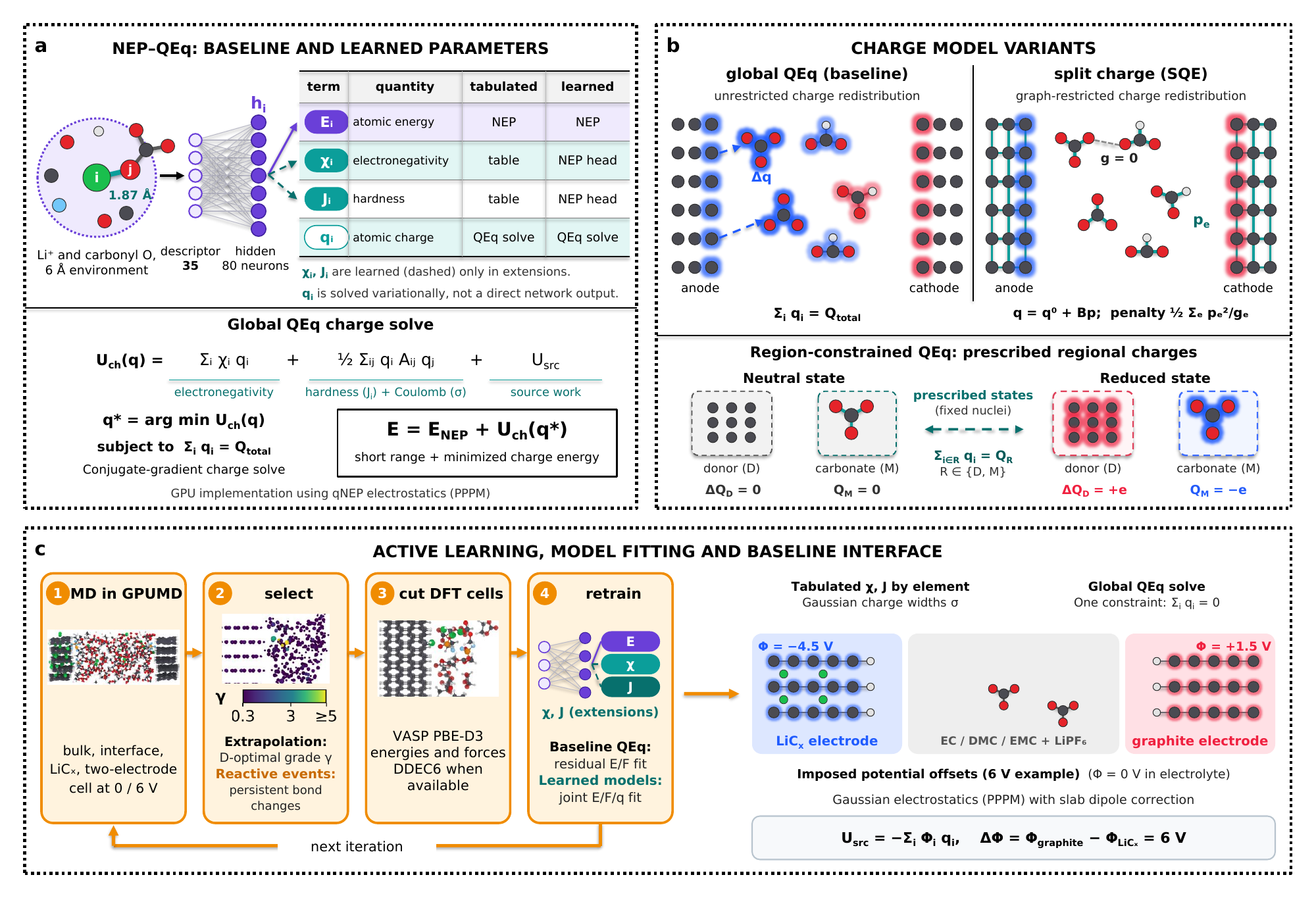}
\caption{\textbf{Charge-aware NEP framework and charge-model comparisons.}
\textbf{(a)} Tabulated and learned NEP--QEq in GPUMD.
\textbf{(b)} Global QEq, internal SQE contacts and prescribed regional states.
\textbf{(c)} Active learning, residual energy and force fitting for production (with joint energy, force and DDEC6-charge fitting for the learned variants), leading to the production cell and imposed offsets for tabulated NEP--QEq (baseline).}
\label{fig:methods-framework}
\end{figure}

Production NEP--QEq uses elementwise $\chi$, $J$ and Gaussian widths $\sigma$ \cite{hu2025dpqeq}. Learned QEq retains the widths $\sigma$ and predicts environment-dependent electronegativities $\chi_i$ and positive hardnesses $J_i$ from the NEP hidden layer (Fig.~\ref{fig:methods-framework}a; SI, Sec.~S1.1 and S2.2).

Split-charge equilibration (SQE) assigns transfers $p_b$ to local contacts \cite{nistor2006sqe}. The incidence matrix $B$ maps each transfer to its two atoms with entries $+1$ and $-1$ (Fig.~\ref{fig:methods-framework}b). The indicator matrix $W$ assigns one wire transfer $w_a$ to each electrode atom, with a common conductance $g_{\rm wire}$. We minimize
\begin{equation}
 \begin{aligned}
 q &= q^0+Bp+Ww, \qquad \sum_a w_a=0,\\
 U_{\rm SQE} &= \chi^\mathsf{T}q+\tfrac12q^\mathsf{T}Aq
   +\sum_b \frac{p_b^2}{2g_b}
   +\sum_a \frac{w_a^2}{2g_{\rm wire}}
   -(\Phi^{(w)})^\mathsf{T}w .
 \end{aligned}
 \label{eq:split-qeq}
\end{equation}
Local NEP features give the reference charges $q^0$ and, with a distance switch, the contact conductances $g_b$ (SI, Sec.~S1.2). Conductances set the cost of equilibrium redistribution. The SQE source offsets act on wire transfers, while the global QEq offsets in Eq.~\eqref{eq:global-qeq} act on atomic charges.

To probe the energetics of localized redox states at fixed coordinates, we also evaluate region-constrained QEq with prescribed group sums $Cq=b_s$, where each row of $C$ sums the charges of one region (SI, Sec.~S1.3). The neutral state ($s=0$) sets the carbonate charge to zero. The reduced state ($s=1$) assigns $-e$ to the carbonate and compensates on the donor. The difference $E_1-E_0$ gives the model cost of this redistribution. SI, Sec.~S1.3 defines the groups and the auxiliary two-state model.

The production cell contains two graphite slabs in ethylene carbonate (EC), dimethyl carbonate (DMC), ethyl methyl carbonate (EMC) and LiPF$_6$ (Figs.~\ref{fig:methods-framework}c and~\ref{fig:model-cell}). At target $Q_{\rm tot}=0$, the imposed offsets are $-4.5$~V on the Li-accepting slab (LiC$_x$), $+1.5$~V on the source slab and zero in the electrolyte. The nominal 6~V is an imposed offset difference without calibration to Li$^+$/Li. Electrostatics use particle--particle particle--mesh (PPPM) and a dipole correction normal to the slabs \cite{yeh1999slab}.

In GPUMD \cite{fan2022gpumd}, we extended qNEP electrostatics \cite{fan2026qnep} to apply the reciprocal potential to trial charges during each conjugate-gradient iteration. Global QEq projects the atomic charge updates, and SQE solves in transfer space with a constraint on the wires. Forces follow from explicit geometry derivatives at the constrained minimum, including the derivatives of the learned charge parameters (SI, Sec.~S1). On a single RTX PRO 4500 Blackwell GPU at 4380 atoms, full MD steps with PPPM charge equilibration take 8.84~ms/step for learned QEq and 55.29~ms/step for interface-trained SQE (versus 1.50~ms/step for short-range NEP alone); scaling up to 35\,040 atoms and solver verification are detailed in SI, Sec.~S1.4 and Table~S5.

\subsection{Reference data and potential training}

The initial training set was seeded from the bulk liquid carbonate electrolyte configurations of Chalykh et al.~\cite{chalykh2025electrolytes} (EC, EMC, and LiPF$_6$ solutions), which were relabeled consistently with PAW and PBE-D3 single-point calculations in VASP \cite{kresse1996vasp,perdew1996pbe,grimme2010d3}. Subsequent active learning expanded this pool to EC/DMC/EMC--LiPF$_6$ electrolytes, bulk graphite, lithiated graphite (LiC$_x$), graphite--electrolyte interfaces, and reactive cuts around bond-breaking events (26\,954 energy--force records representing 25\,217 unique geometries in total; SI, Sec.~S2.1 and Table~S3). Matched spin-polarized calculations probe sensitivity for paths with possible radical products (SI, Sec.~S3.4 and Fig.~S5).

Born effective charges, which qNEP can use as targets, are polarization derivatives defined for insulators; in a metallic electrode the static field is screened and they cannot be assigned atom by atom. We therefore fit static DDEC6 atomic populations, defined for both the electrolyte and conducting graphite \cite{manz2016ddec6}, which can be summed over reactants, products and donors.

The production tabulated NEP--QEq uses the residual targets
\begin{equation}
 E_{\rm target}=E_{\rm DFT}-U_{\rm QEq},\qquad
 \mathbf F_{\rm target}=\mathbf F_{\rm DFT}-\mathbf F_{\rm QEq}.
\end{equation}
For the learned variants, the NEP body and charge parameters are fitted jointly to total energies, forces and DDEC6 atomic charges (SI, Sec.~S2.2). We compare two learned variants---a background-trained NEP--QEq (background E/F and the primary DDEC6 set) and an interface-trained NEP--SQE (additionally fitted to targeted interface paths)---alongside compact fine-tuned MACE-MPA-0 and zero-shot MACE-OMOL-0 \cite{batatia2025foundation,levine2025omol,macefoundations} (Table~S4 lists all models). MACE-OMOL-0 is evaluated zero-shot with its native $\omega$B97M-V/def2-TZVPD reference (SI, Sec.~S2.3).

\subsection{Active learning and reaction benchmarking}

A D-optimality grade guided the selection of unfamiliar local NEP environments for DFT labeling \cite{podryabinkin2017al,wang2026nepmaker}. Later reaction-driven sampling added geometries around persistent bond changes in MD and metadynamics (SI, Sec.~S3).

Production MD ran for 30~ns at 450~K (Bussi--Donadio--Parrinello NVT thermostat, 0.5~fs step), with 18 neutral Li atoms inserted sequentially at the source face while holding total cell charge at zero and restraining outer slab atoms along the cell normal. QEq determines the resulting charge redistribution. Quantitative species analysis uses the 10--30~ns window after exact charge projection was enforced (SI, Sec.~S3.3).

Atom indices track the solvent molecules, and changes in covalent connectivity identify products. Model nudged elastic bands guided the selection of DFT single points from MD-event cuts, metadynamics paths and molecular probes \cite{henkelman2000ci}. SI, Sec.~S3.4 describes the EMC ethyl--O example.

The benchmark uses 160 spin-unpolarized (\texttt{ISPIN=1}) single points on 28 common paths; 93 of the 160 images, including the tracked EMC cut, have odd electron counts. Energies use the first image as the zero for each method. The comparison uses sampled maxima, last-image energies and Cartesian force errors. The maxima are defined on selected geometries, distinct from activation barriers on optimized DFT paths. For the charge-solver control we held the short-range energy, $\chi$ and $J$ fixed and switched from SQE to global QEq on the same geometries.

\section{Results}
\label{sec:results}

\subsection{Long-time reactive dynamics at the graphite--electrolyte interface}
\label{sec:reactive-md}

The 30~ns trajectory followed a graphite--carbonate interface as neutral Li was periodically added at the source face (Fig.~\ref{fig:reactive-md}b). By 10~ns, four of the ten added atoms had reached the zone at the accepting graphite edge, and by 30~ns, nine of the 18 added atoms were located in this zone (Fig.~\ref{fig:reactive-md}b; final spatial distribution in Fig.~\ref{fig:reactive-md}a). The following analysis uses the 10--30~ns window, after the initial 10~ns where the speed of Li movement toward anode was tracked.

\begin{figure}[!htbp]
\centering
\includegraphics[width=\textwidth]{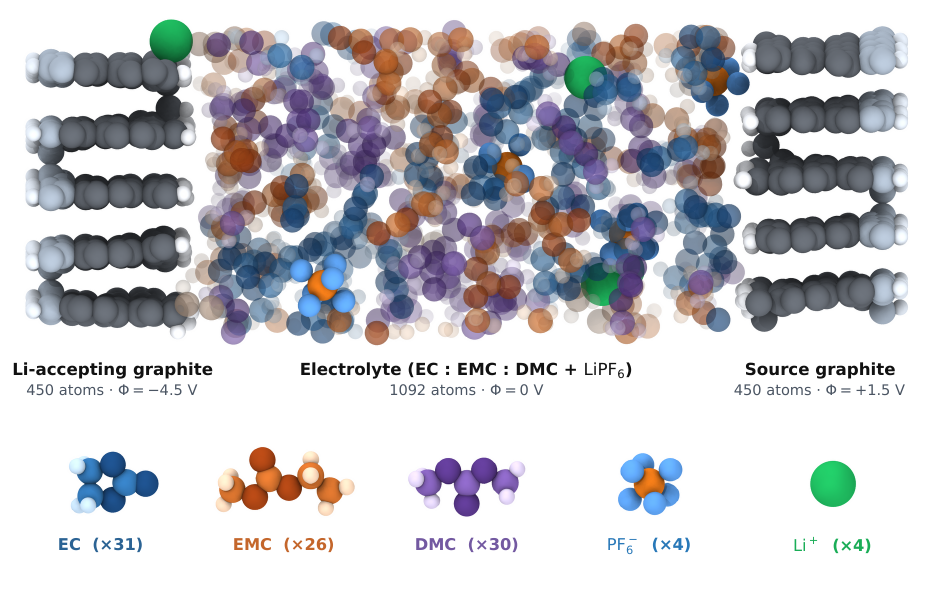}
\caption{\textbf{Initial two-electrode graphite--electrolyte simulation cell.}
Top: side view of the 1992-atom periodic cell showing the two 450-atom H-terminated five-layer graphite electrodes separated by a 1092-atom carbonate electrolyte slab. The lighter-colored atoms on outer parts of electrodes are fixed along $x$-axis and free in $yz$-plane during dynamics.
Bottom: representations and counts of the electrolyte constituents: 31 EC (blue), 26 EMC (orange), 30 DMC (purple), 4 $\mathrm{PF_6^-}$ (orange P, blue F) and 4 initial $\mathrm{Li^+}$ (green; 18 additional $\mathrm{Li^+}$ ions are inserted near the source face during the 30~ns run).}
\label{fig:model-cell}
\end{figure}

\begin{figure}[!htbp]
\centering
\includegraphics[width=\textwidth]{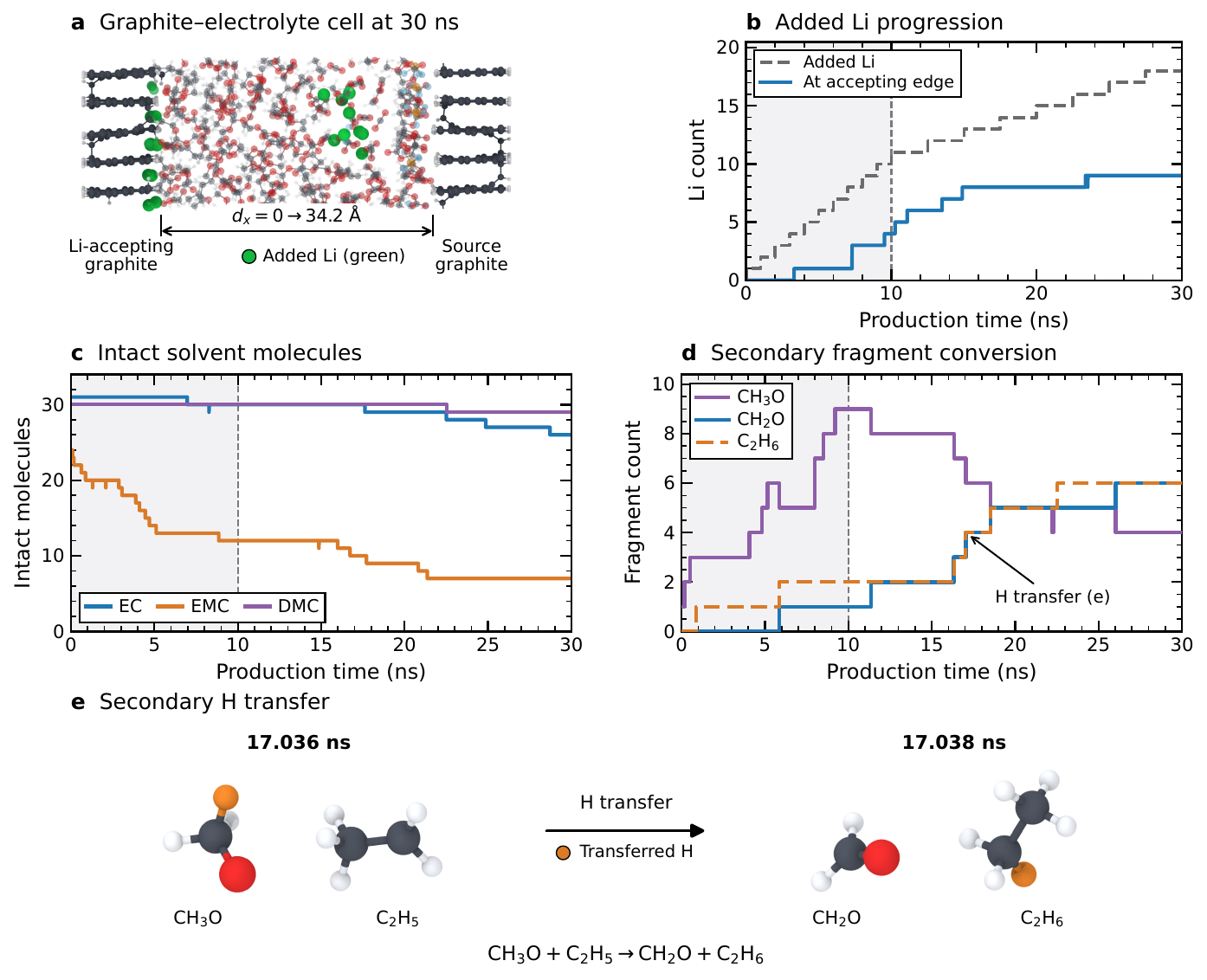}
\caption{\textbf{Reactive dynamics of the graphite--carbonate interface with tabulated NEP--QEq.}
\textbf{(a)} Interface at 30~ns (viewed parallel to the graphene sheets across the electrolyte gap $d_x = 0\to 34.2$~\AA{}), with added Li highlighted in green.
\textbf{(b)} Cumulative counts of Li atoms added near the source face and of added Li atoms reaching the accepting-edge zone ($11\,\text{\AA}\le x\le x_{\rm edge}+1\,\text{\AA}$, where $x$ is measured from the left box boundary and $x_{\rm edge}$ is the largest $x$ coordinate of the accepting electrode).
\textbf{(c,d)} Counts of intact carbonates and reacting secondary fragments ($\mathrm{CH_3O}$, $\mathrm{CH_2O}$ and $\mathrm{C_2H_6}$). Shading in (a--c) marks the first 10~ns.
\textbf{(e)} Local configurations immediately before and after H transfer from methoxy to ethyl, with the transferred H atom highlighted in orange.}
\label{fig:reactive-md}
\end{figure}

From a loaded cell containing 31 ethylene carbonate (EC), 26 ethyl methyl carbonate (EMC) and 30 dimethyl carbonate (DMC) (1992 atoms total; Fig.~\ref{fig:model-cell}), 31 EC, 23 EMC and 30 DMC remained intact at 0~ns after the 50~ps equilibration, and 30 EC, 12 EMC and 30 DMC remained intact at 10~ns; between 10 and 30~ns, five of the 12 remaining EMC, four of 30 EC and one of 30 DMC underwent persistent bond cleavage, leaving 7, 26 and 29 intact molecules at 30~ns, respectively (invariant to $\pm 0.05$~\AA{} cutoff shifts; Fig.~\ref{fig:reactive-md}c and SI, Sec.~S3.3). EMC had the largest fractional loss in this trajectory.

The products also changed throughout the continuation (Fig.~\ref{fig:reactive-md}d). Counts of $\mathrm{CH_2O}$ and $\mathrm{C_2H_6}$ components increased from one to six and two to six, respectively. The $\mathrm{CH_3O}$ count decreased from nine to four, while $\mathrm{CO_2}$ was already abundant at 10~ns and changed from ten to eleven. Three of the ten persistent solvent losses occurred within 5~\AA{} of the accepting edge and six within 10~\AA{}. The four remaining events occurred 20--27~\AA{} from that edge. At 30~ns, the five $\mathrm{C_2H_5}$ components were within 2.1~\AA{} of the accepting edge along the cell normal, whereas ten of the eleven $\mathrm{CO_2}$ components were more than 19~\AA{} away.

Tracking atom identities resolved both primary and secondary transformations. At \~16 ns, the ethyl--O distance of one EMC molecule increased from 1.38 to 2.46~\AA{}, giving ethyl and carbonate fragments. In a separate event at 17~ns, an ethyl fragment took H from a methoxy fragment to form ethane and formaldehyde (Fig.~\ref{fig:reactive-md}e). The fragments in the second event came from two other EMC molecules. Their reaction gives one route by which an error in the chemistry that supplies such fragments can affect later products. We used the tracked ethyl--O cleavage to check the energy of a primary step against DFT.

\subsection{Reaction energetics on matched geometries}
\label{sec:matched}

\begin{figure}[!htbp]
\centering
\includegraphics[width=\textwidth]{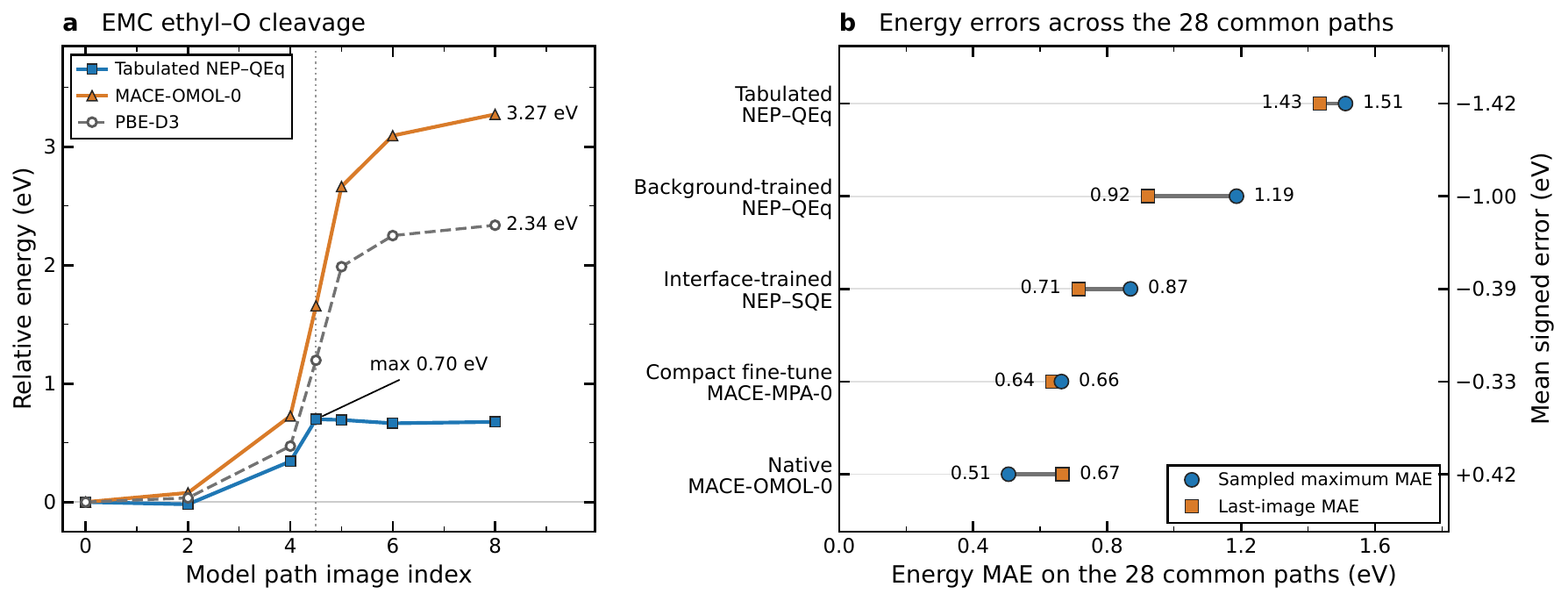}
\caption{\textbf{Reaction energies on matched geometries.}
\textbf{(a)} Computed energy profiles for seven selected geometries for the tracked ethyl--O cleavage of EMC on the neutral cut. The abscissa indexes the model-generated path, including one refined image (vertical dotted line).
\textbf{(b)} Sampled-maximum and last-image energy MAEs (left) and maximum-energy mean signed errors (right) on the 28 common paths. MACE-MPA-0 uses the compact fine-tune. The initial image sets the energy zero separately for each path and method.}
\label{fig:benchmarks}
\end{figure}

We evaluated the tracked ethyl methyl carbonate cleavage on seven common geometries of a neutral 129-atom cut (Fig.~\ref{fig:benchmarks}a and Fig.~S4). 
The highest sampled energy relative to the first image for each method was 0.70~eV for the trajectory potential and 2.34~eV for PBE-D3. 
MACE-OMOL-0 gave 3.27~eV on the same images, see dashed line in Fig.~\ref{fig:benchmarks}a.
Thus, the trajectory potential gave lower value compared to sampled PBE-D3 by 1.64~eV on this cut (the tracked cut has an odd electron count and no spin-polarized reference; on a related Li-assisted EMC probe, spin polarization lowers the cleaved image by 0.30~eV relative to the first image, Fig.~S5b).

The tendency to predict low maxima extends beyond this event.
The production potential gave lower maxima than PBE-D3 on 25 of the 28 common paths, with a mean signed error of $-1.42$~eV and a mean absolute error (MAE) of 1.51~eV (Fig.~\ref{fig:benchmarks}b).
Its last-image energy MAE was 1.43~eV. Background-trained NEP--QEq and interface-trained NEP--SQE reduced the maximum-energy MAE to 1.19 and 0.87~eV (mean signed errors $-1.00$ and $-0.39$~eV), with path-averaged Cartesian force errors of 0.259 and 0.314~eV/\AA{} (path-averaged as defined in SI, Sec.~S3.4; pooled RMSEs in Fig.~S1b,e,h). Compact fine-tuned MACE-MPA-0 gave a maximum-energy MAE of 0.66~eV (mean signed error $-0.33$~eV) and a force error of 0.153~eV/\AA{}. Native MACE-OMOL-0 gave the lowest maximum-energy MAE (0.51~eV) but a positive mean signed error ($+0.42$~eV) and a larger force error than the trajectory potential (0.425 versus 0.290~eV/\AA{}), consistent with its hybrid DFT reference ($\omega$B97M-V/def2-TZVPD; SI, Sec.~S2.3).

The matched benchmark compares the models with their respective training data and charge treatments. It leaves open how much of the discrepancy comes from charge equilibration. We examined redistribution separately on fixed geometries, where the response of the same charge parameters can be compared under two solvers.

\subsection{Charge redistribution in separated and reacting carbonates}
\label{sec:charge-redistribution}

\begin{figure}[!htbp]
\centering
\includegraphics[width=\textwidth]{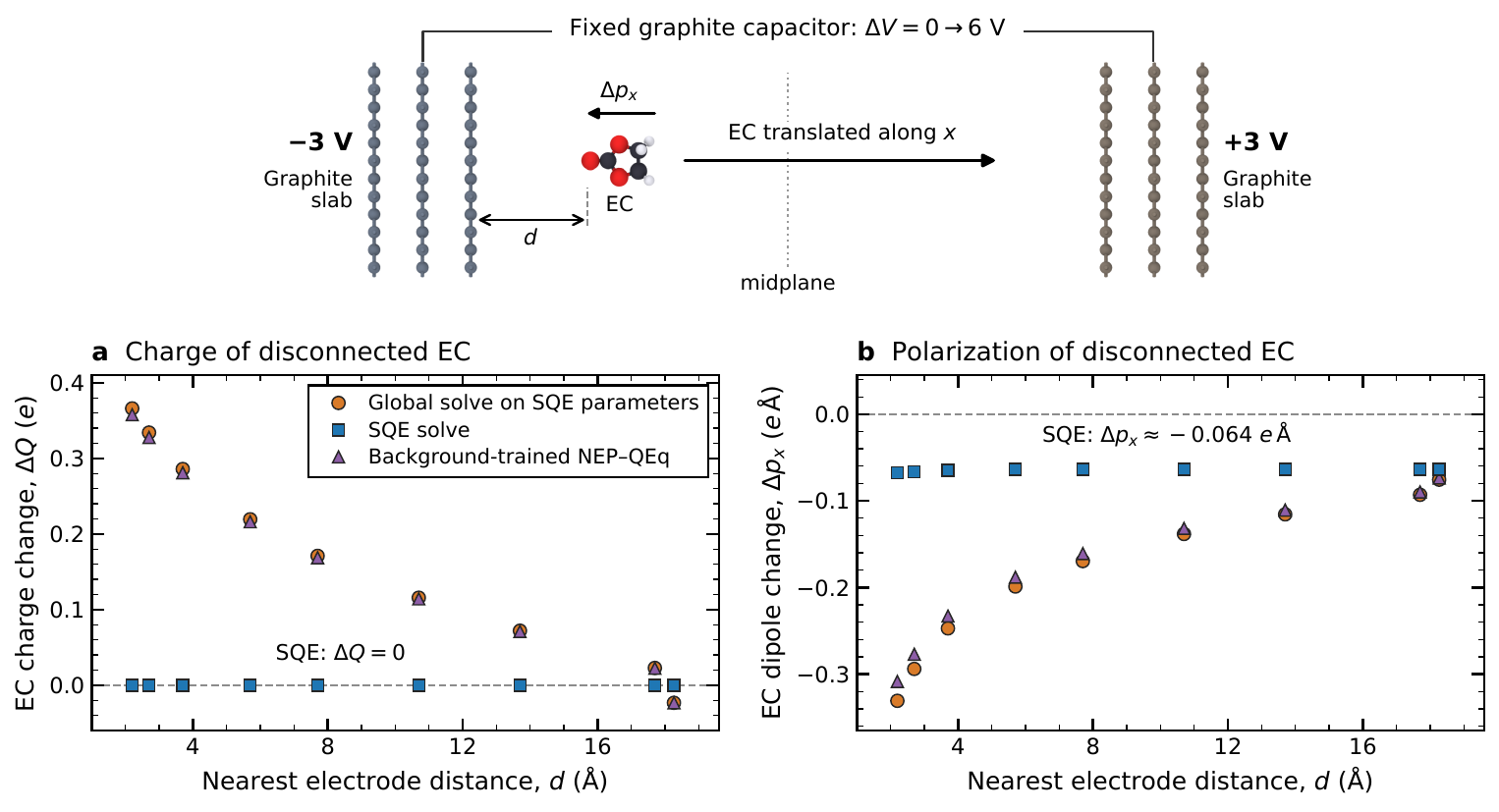}
\caption{\textbf{Charge and polarization response of disconnected EC in a fixed graphite capacitor.}
Top: orthographic schematic of the 586-atom capacitor cell as disconnected EC is translated along $x$ under an imposed 0 to 6~V source difference.
\textbf{(a,b)} Changes in molecular net charge and the slab-normal dipole about the molecular geometric centroid as a function of nearest-electrode distance $d$ for EC configurations outside the electrode contact graph.}
\label{fig:charge-response}
\end{figure}

In the fixed graphite capacitor, changing the source difference from 0 to 6~V changed the charge of an EC molecule 10.7~\AA{} from the nearest electrode by $+0.114\,e$ with background-trained NEP--QEq (Fig.~\ref{fig:charge-response}a). With the electronegativities and hardnesses from the SQE fit, solving globally gave $+0.116\,e$; in global QEq the disconnected molecule equilibrates with the cell-wide chemical potential, losing electron density next to the negative slab with the shift vanishing near the midplane. Solving in transfer space conserved the molecular charge for these disconnected geometries. Local transfers still changed the slab-normal molecular dipole by about $-0.064\,e$\,\AA{} (Fig.~\ref{fig:charge-response}b). In this control the atomic coordinates, contact graph and reference charges were fixed.

A reacting molecule has different requirements. As EC opened in two neutral LiC$_6$ contact cuts, DDEC6 assigned changes of $-0.93\,e$ and $-1.04\,e$ to EC and $+0.75\,e$ and $+1.00\,e$ to the respective graphite donors (Figs.~\ref{fig:held-contact}a--c). The tabulated model gave EC changes of $-0.033\,e$ and $-0.017\,e$. The learned global QEq gave $-0.27\,e$ and $-0.26\,e$, and interface-trained SQE gave $-0.18\,e$ and $-0.14\,e$, even though both learned models reproduce held-out DDEC6 charges to 0.03~$e$ RMSE (Fig.~S1f,i). In each model the changes leave the reacting EC much less negative relative to its closed-geometry charge than in the DDEC6 partition, and the compensating positive change on the graphite donor stays at most $+0.13\,e$ (at contact~2, interface-trained SQE gives $-0.04\,e$ on the donor, Fig.~\ref{fig:held-contact}c, with the balance residing in the surrounding electrolyte). At the second contact, switching from SQE to the global solver at fixed $\chi,J$ changed $\Delta Q_{\rm EC}$ from $-0.14\,e$ to about $-0.26\,e$. The change recovers only part of the DDEC6 redistribution. This comparison separates the effect of the solve at one reacting contact from the effect of refitting the potential.

\subsection{Energetics of prescribed molecular charge states}
\label{sec:prescribed}

Regional QEq lets us compare a prescribed neutral solvent state and a state in which it carries $-e$, with the opposite change on its donor (Fig.~S6). At intact geometries and zero bias, a two-state model trained on EC contacts (Table~S4) yields positive reduction gaps $E_1-E_0$ for EC ($+0.47$~eV) but negative gaps for EMC ($-0.54$~eV) and DMC ($-0.16$~eV), inverting the expected reduction order and illustrating the risk of unconstrained charge-functional extrapolation without state-resolved references.

\begin{figure}[!htbp]
\centering
\includegraphics[width=\textwidth]{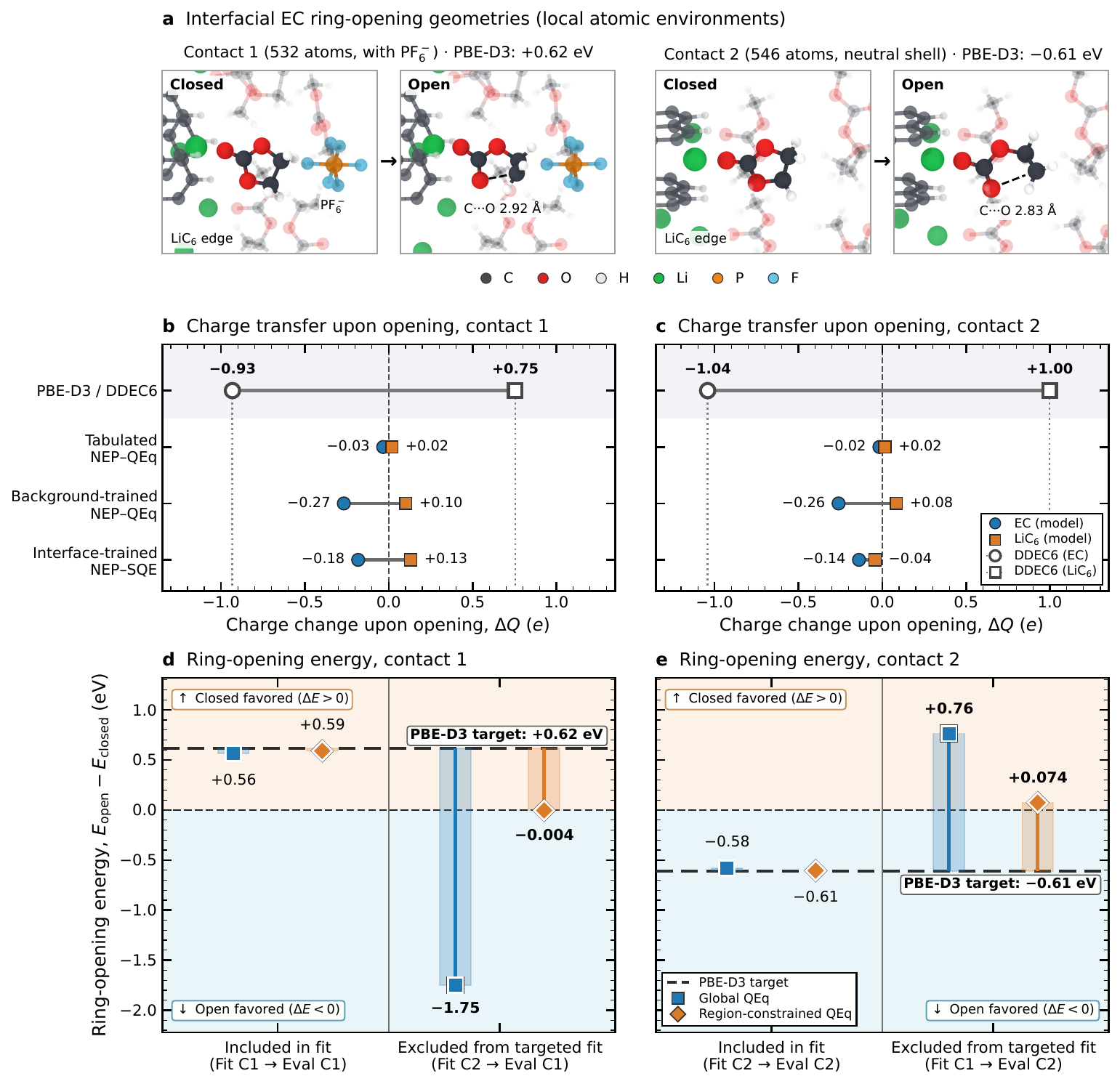}
\caption{\textbf{Interfacial structure, charge transfer, and ring-opening energies at two EC--LiC$_6$ contacts.}
\textbf{(a)} Local closed- and open-ring geometries for contact 1 (532 atoms, with a nearby $\mathrm{PF_6^-}$ ion, PBE-D3 $E_{\rm open}-E_{\rm closed}=+0.62$~eV) and contact 2 (546 atoms, neutral carbonate shell, $-0.61$~eV).
\textbf{(b,c)} Net-charge differences on EC and the LiC$_6$ graphite donor between open- and closed-ring geometries compared with spin-unpolarized PBE-D3/DDEC6.
\textbf{(d,e)} Ring-opening energies on each contact when included in the targeted fit (left half of each panel) and when excluded from the targeted fit after training on the other contact (right half). The regional model evaluates $E_-(\mathrm{open})-E_-(\mathrm{closed})$ at the same fixed coordinates.}
\label{fig:held-contact}
\end{figure}

We next compared ring-opening energies on the two EC contacts, excluding each contact in turn from the targeted fit (Figs.~\ref{fig:held-contact}d,e). Both model variants start from the same background-trained QEq parameters. The regional fit evaluates the lower adiabatic two-state energy $E_-$ (SI, Sec.~S1.3) at both endpoints; with the weak coupling used here, $E_-$ is effectively the lower of the two diagonal energies. When contact~1 was excluded from the targeted fit, the global model gave $E_{\rm open}-E_{\rm closed}=-1.75$~eV and the regional model gave $-0.004$~eV, against $+0.62$~eV from PBE-D3. When contact~2 was excluded, the values were $+0.76$ and $+0.074$~eV, against $-0.61$~eV. On both excluded contacts, the regional model predicts near-zero ring-opening energies, so its errors (0.62 and 0.68~eV) are comparable to those of a trivial $\Delta E=0$ predictor; the reduction relative to global QEq mainly reflects the large overshoot of the global fit, and the regional model still places the endpoints in the opposite order in each case. Both models recover the signs for contacts included in their respective fits. The two-contact test thus exposes a transferability error that is harder to see from charges or training energies alone.

\section{Discussion}

Our results separate three layers of evidence: the sequence of primary cleavages and secondary fragment reactions in a single driven trajectory (Fig.~\ref{fig:reactive-md}), the energy discrepancies at discrete sampled maxima on matched neutral cuts against PBE-D3 (Fig.~\ref{fig:benchmarks}), and fixed-geometry controls that probe candidate causes. The 30~ns run at 450~K with periodic Li addition and imposed electrode offsets shows how fragments from primary decomposition can feed secondary chemistry, while its solvent-loss fractions describe only that trajectory. Quantitative reaction kinetics or solvent-reduction selectivity would require validated energetics and independent trajectories under calibrated electrochemical conditions. Because the benchmark cuts are neutral and omit the biased electrodes, Fig.~\ref{fig:benchmarks} does not attribute specific events in Fig.~\ref{fig:reactive-md} to one error source; rather, it demonstrates a substantial underestimation of bond-breaking energetics on selected configurations that can bias the fragment pool feeding secondary chemistry.

The matched benchmark localizes energy discrepancies to identical nuclear coordinates, where differences in training coverage, loss weighting, and model form all enter the comparison. Spin polarization introduces a reference uncertainty of up to $\pm 0.34$~eV in relative path energies on tested radical cuts (Fig.~S5; SI, Sec.~S3.4). This does not affect the $\sim 1.5$~eV underestimation by tabulated NEP--QEq, but is comparable to the 0.15--0.21~eV gaps between adjacent finer models in Fig.~\ref{fig:benchmarks}b and leaves the spin sensitivity of both the tracked EMC cut and the radical-forming EC--LiC$_6$ contacts unresolved; we therefore treat the benchmark as a diagnostic of large systematic errors rather than a fine-grained model ranking.

The disconnected and reacting EC controls directly establish two complementary limitations of the tested charge-aware NEP implementations on fixed geometries. When atomic coordinates, contact graph, and reference charges are held fixed in the capacitor control, global QEq leaks fractional charge onto electronically disconnected EC under a 0 to 6~V source change, whereas SQE conserves the molecular net charge while retaining local dipolar polarization (Figs.~\ref{fig:charge-response}a,b). When a transfer path is needed during EC ring opening at two LiC$_6$ contacts, however, all tested NEP--QEq and NEP--SQE fits recover only a small fraction of the DDEC6 charge redistribution (Figs.~\ref{fig:held-contact}b,c). Switching from SQE to global QEq at fixed $\chi$ and $J$ restores bias-induced leakage on disconnected EC in the capacitor control and shifts $\Delta Q_{\rm EC}$ from $-0.14\,e$ to about $-0.26\,e$ in the contact-2 control---recovering only part of the $-1.04\,e$ DDEC6 change. Thus, removing the SQE transfer constraints at fixed parameters does not by itself recover the missing interfacial redistribution. Equilibrium DDEC6 labels constrain the charge distribution at the reference minimum, leaving the energetic cost of alternative charge distributions at the same coordinates largely unconstrained \cite{verstraelen2011parameters}.

The regional comparison makes that energetic bottleneck explicit. Imposing prescribed neutral and reduced regional charges avoids the large overshoot of global QEq on both EC contacts excluded from their respective targeted fits, but predicts near-zero ring-opening energies (comparable in error to $\Delta E=0$) and still retains the wrong endpoint ordering in each case (Figs.~\ref{fig:held-contact}d,e), while the prescribed-state gaps at intact geometries remain untested against state-resolved electronic references (Fig.~S6). Because the two contacts differ by 1.23~eV in PBE-D3 reaction energy and each targeted fit trains on only one contact, limited training coverage, unconstrained diagonal gaps $E_1-E_0$, and a state-independent short-range NEP energy can all contribute to this transferability error. Taken together, these findings characterize concrete failure modes of the tested charge-equilibration implementations rather than a universal shortcoming of QEq. Whether incorporating state-resolved reference energies and forces for competing localized states at matched donor and Li coordination, coupling the short-range energy directly to the electronic state \cite{weber2025mpnice,wei2026reduction}, or introducing dynamical transfer rules as reacting fragments and donors evolve resolves these errors remains a hypothesis for targeted future testing.

\section{Conclusions}

We implemented GPU global and split-charge equilibration for NEP in GPUMD and used a tabulated NEP--QEq potential to simulate a graphite--carbonate interface over 30~ns. The trajectory resolved coupled primary EMC cleavage and secondary H transfer between fragments, while matched-geometry checks against PBE-D3 showed underestimated sampled maxima on 25 of 28 paths (MAE 1.51~eV). Fixed-geometry controls isolate a three-level hierarchy of requirements for charge-aware electrochemical MLIPs: as guaranteed by construction, SQE suppresses bias-driven charge leakage onto disconnected molecules while preserving dipolar polarization; all tested NEP--QEq and NEP--SQE variants still capture only a fraction of DDEC6 interfacial charge transfer during EC ring opening; and prescribing neutral and reduced regional states avoids the large overshoot of global QEq on excluded contacts without recovering the PBE-D3 ordering or surpassing a trivial zero-energy predictor. Resolving both interfacial charge redistribution and the relative energetics of competing charge states therefore remains necessary to move from sampling candidate SEI reaction cascades to predicting interfacial reactivity.

\section*{Acknowledgments}

This work was supported by the Russian Science Foundation under grant No.~26-73-32002 (\textit{Digital platform for predictive design of next-generation lithium-ion batteries}, \url{https://rscf.ru/en/project/26-73-32002/}).

\section*{Data and code availability}

Details of the reference calculations, charge solvers, and model parameters are provided in the Supporting Information. The GPUMD implementation, trained potentials, benchmark geometries, and analysis scripts will be made publicly available in an updated version of this preprint or upon journal submission.

\setlength{\bibsep}{1pt plus 0.5pt}
\renewcommand{\bibfont}{\small}
\bibliographystyle{unsrtnat}
\bibliography{references}

\clearpage
\setcounter{section}{0}
\setcounter{table}{0}
\setcounter{figure}{0}
\setcounter{equation}{0}
\renewcommand{\thesection}{S\arabic{section}}
\renewcommand{\thetable}{S\arabic{table}}
\renewcommand{\thefigure}{S\arabic{figure}}
\renewcommand{\theequation}{S\arabic{equation}}
\renewcommand{\theHsection}{S\arabic{section}}
\renewcommand{\theHtable}{S\arabic{table}}
\renewcommand{\theHfigure}{S\arabic{figure}}
\renewcommand{\theHequation}{S\arabic{equation}}

\section*{Supporting Information}

\section{Charge models and GPU implementation}
\label{sec:si-solvers}

\subsection{Global QEq in GPUMD}

Table~\ref{tab:qeq-elements} gives the production parameters. Charges and transfers are in $e$, $\chi$ and source coefficients in eV/$e$, $J$ and $K$ in eV/$e^2$, and conductances in $e^2$/eV. The Coulomb constant is $k_e=14.399645$~eV\,\AA{}/$e^2$. For isolated Gaussian charges the off-diagonal entries are
\[
 K_{ij}=k_e\frac{\operatorname{erf}(\beta_{ij}r_{ij})}{r_{ij}},
 \qquad \beta_{ij}=\frac{1}{\sqrt{2(\sigma_i^2+\sigma_j^2)}} .
\]
In the periodic implementation the real-space contribution uses
$k_e[\operatorname{erf}(\beta_{ij}r_{ij})-\operatorname{erf}(\alpha r_{ij})]/r_{ij}$.
The Ewald parameter is $\alpha=\pi/r_c$, with $r_c=6$~\AA{} in production. The self terms in $K$ are $k_e/(\sqrt{\pi}\sigma_i)-2k_e\alpha/\sqrt{\pi}$, with $J_i$ added separately in $A$. Direct Ewald and PPPM use this splitting with a slab correction along $x$ \cite{yeh1999slab}.

\begin{table}[htbp]
\centering
\caption{Element parameters for the fixed production QEq table \cite{hu2025dpqeq}. The same widths $\sigma$ are retained in the learned models.}
\label{tab:qeq-elements}
\begin{tabular}{lrrr}
\toprule
Element & $\chi$ (eV/$e$) & $J$ (eV/$e^2$) & $\sigma$ (\AA)\\
\midrule
C  &  5.8678 &  7.0000 & 0.76\\
F  &  9.0000 &  8.0000 & 0.57\\
H  &  5.3200 &  7.4366 & 0.31\\
Li & $-3.0000$ & 10.0241 & 1.28\\
O  &  8.5000 &  6.9989 & 0.66\\
P  &  1.8000 &  7.0946 & 1.07\\
\bottomrule
\end{tabular}
\end{table}

Let $P=I-\mathbf 1\mathbf 1^\mathsf{T}/N$ and take a starting charge $q_{\rm ref}$ with the prescribed total. We solve for an increment in the range of $P$ using
\[
 PAP\,\delta q=-P(Aq_{\rm ref}+\chi-\Phi^{(q)}),
 \qquad q=q_{\rm ref}+\delta q.
\]
We initialize from the preceding MD step and use a double-precision sum in the final charge projection. Production uses a projected-gradient RMS tolerance of $10^{-4}$~eV/$e$ and a 300-iteration cap.

The qNEP mesh gives the reciprocal part of $Av$ for each trial vector $v$ \cite{fan2022gpumd,fan2026qnep}. At stationarity $\nabla_q U=-\lambda\mathbf 1$ and $\mathbf 1^\mathsf{T}dq=0$, so the implicit derivative through $q$ vanishes. The remaining derivative is
\[
 dU=q^\mathsf{T}d\chi+\tfrac12\sum_i q_i^2 dJ_i+
           \tfrac12q^\mathsf{T}(dK)q-q^\mathsf{T}d\Phi^{(q)} .
\]
The production $\chi$, $J$ and offsets are constant. In learned QEq, element-specific linear readouts from the NEP hidden layer predict $\chi_i$ and an unconstrained raw hardness $u_i$, with positive hardness enforced as $J_i = J_{\min} + \operatorname{softplus}(u_i)$ ($J_{\min}=4$~eV/$e^2$ in the interface-trained SQE fit), and the $\chi_i,J_i$ derivatives propagate through the NEP features.

\subsection{SQE in GPUMD}

We build one oriented edge per eligible element pair within its minimum-image cutoff. For pair class $c$, let $x=\operatorname{clip}[(r-r_{\rm on,c})/(r_{\rm off,c}-r_{\rm on,c}),0,1]$. The distance switch is $f(x)=1-10x^3+15x^4-6x^5$. Hidden features $h_{ik}$ and $h_{jk}$ give
\[
 g^{\rm raw}_{ij}=f(x)\exp\!\left(b_c+\sum_k a_{ck}h_{ik}h_{jk}\right),
 \qquad
 g_{ij}=g_{\max}\tanh(g^{\rm raw}_{ij}/g_{\max}).
\]
The symmetric feature product is independent of edge orientation. The interface-trained NEP--SQE uses $g_{\max}=25$~$e^2$/eV, hardness lower bound $J_{\min}=4$~eV/$e^2$ and the windows in Table~\ref{tab:sqe-windows} (Fig.~\ref{fig:si-switch}).

\begin{table}[htbp]
\centering
\caption{Contact windows for the interface-trained NEP--SQE. Distances are in \AA.}
\label{tab:sqe-windows}
\begin{tabular}{lrr@{\qquad}lrr}
\toprule
Pair & $r_{\rm on}$ & $r_{\rm off}$ & Pair & $r_{\rm on}$ & $r_{\rm off}$\\
\midrule
C--H  & 1.30 & 1.65 & F--F   & 1.60 & 1.80\\
C--O  & 1.60 & 1.85 & C--F   & 1.55 & 1.75\\
C--C  & 1.65 & 1.85 & F--H   & 1.10 & 1.30\\
F--P  & 1.80 & 2.10 & C--P   & 1.85 & 2.05\\
O--P  & 1.70 & 1.95 & Li--O  & 2.20 & 2.60\\
H--O  & 1.15 & 1.35 & F--Li  & 2.20 & 2.60\\
H--H  & 0.90 & 1.20 & C--Li  & 2.40 & 2.80\\
O--O  & 1.55 & 1.75 & Li--Li & 3.00 & 3.30\\
\bottomrule
\end{tabular}
\end{table}

The reference-charge head supplies $\widetilde q_i^0$. For each prescribed group $G$, the reference charges are
\[
 q_i^0=\widetilde q_i^0-\frac{1}{|G|}\sum_{j\in G}\widetilde q_j^0
                            +\frac{Q_G^0}{|G|}.
\]
We center each electrode and the electrolyte as distinct groups. Centering fixes the aggregate electrolyte reference charge. At fixed geometry an isolated unwired molecule retains its own reference sum, which can be nonzero.

Let $T=[B\ W]$ and let $S$ be diagonal with entries $\sqrt{g}$. The scaled transfers are $Su$. On wire $a$, $k_a=1$ and $\ell_a=-\Phi^{(w)}_a$. Both are zero on contacts.

With $q=q^0+TSu$, the Hessian, right-hand side and constraint vector are
\[
 H=I+ST^\mathsf{T}ATS,\qquad
 b=-ST^\mathsf{T}(\chi+Aq^0)-S\ell,\qquad c=Sk.
\]
We solve $Hu_1=b$ and $Hu_2=c$ and use $u=u_1-u_2(c^\mathsf{T}u_1)/(c^\mathsf{T}u_2)$ to impose $c^\mathsf{T}u=0$. The unwired solve uses $u_1$ alone. The wired run uses a diagonal preconditioner, $g_{\rm wire}=10$~$e^2$/eV, a relative residual tolerance of $10^{-6}$ and a 1000-iteration cap. At the next MD step, surviving pairs and wires retain their guesses and new entries start at zero.

A common shift of the SQE offsets $\Phi^{(w)}$ leaves $U_{\rm SQE}$ unchanged since $\sum_a w_a=0$, and a shift $\delta$ in the global QEq offsets $\Phi^{(q)}$ adds $-\delta Q$, with $Q=Q_{\rm tot}$ for all atoms or $Q=Q_{\rm elec}$ for the electrodes alone.

At fixed $u$, the reference and conductance derivatives add
$(\mu_i-\overline{\mu}_G)d\widetilde q_i^0$ and
$(B^\mathsf{T}\mu)_b u_b\,d\sqrt{g_b}$, respectively, where $\mu=\chi+Aq$ and $\overline\mu_G$ is the mean in $G$. The conductance derivative includes the distance switch and NEP features.

\subsection{Region-constrained QEq and state mixing in Python}

The carbonate, donor and remaining electrolyte have prescribed sums $(0,0,0)$ or $(-1,+1,0)$~$e$. The donor is the LiC$_6$ region in the fixed-contact EC cuts and both electrodes in the full-cell voltage profiles. In the full-cell profiles, the source term is $-VQ_{\rm graphite}$ with LiC$_6$ at the model zero. Because $Q_{\rm donor}$ changes from $0$ to $+e$ between states $s=0$ and $s=1$ while $\Phi_{\rm elyte}=0$, shifting both electrode offsets by a common constant $\delta$ shifts $E_1-E_0$ identically by $-\delta e$; the $+6$~V shift in Fig.~\ref{fig:si-states} therefore reflects the gauge $\Phi_{\mathrm{LiC_6}}=0$, $\Phi_{\rm graphite}=+V$ relative to the electrolyte rather than $\Delta\Phi$ alone. The nonempty, disjoint regions partition the cell, so $CC^\mathsf{T}$ is diagonal and the regional targets set the total charge.

With the source coefficient incorporated in $\chi_{\rm eff}$, the direct solve uses
\[
 \begin{pmatrix} A & C^\mathsf{T}\\ C&0\end{pmatrix}
 \begin{pmatrix}q_s\\\lambda_s\end{pmatrix}
 =\begin{pmatrix}-\chi_{\rm eff}\\ b_s\end{pmatrix}.
\]
Projected CG subtracts each region's mean using $I-C^\mathsf{T}(CC^\mathsf{T})^{-1}C$. Two right-hand sides give the neutral solution and the increment to the reduced state. At the same coordinates the short-range energy cancels in $E_1-E_0$.

Figure~\ref{fig:si-states} shows the diagonal energies $E_0,E_1$ along the fixed full-cell paths. The two-state model uses
\[
 E_-=\tfrac12(E_0+E_1)-\sqrt{\tfrac14(E_1-E_0)^2+t(R)^2}.
\]
For the EC contacts, $t(R)=0.10[1-10x^3+15x^4-6x^5]$~eV, with $x$ the clipped Li--O coordinate from 2.1 to 4.5~\AA{}. The coupling is phenomenological. The two-state fits use $E_-$, its forces and charges averaged with the squared components of the lower eigenvector. Background geometries without assigned states use global QEq.

Across 368 fixed images, setting $t=0$ or doubling $t(R)$ changed $E_-$ by at most 3.4 and 4.3~meV, respectively, both on the 0~V EC path.

\subsection{Numerical verification}

\emph{Global QEq.} Direct Ewald on four charge-projected production frames gave charge RMS differences of at most $4.1\times10^{-6}$~$e$ from PPPM. On the fixed learned-QEq configuration, switching from PPPM to Ewald changed the force RMS by 0.0209~meV/\AA{}.

\emph{SQE.} At the 6~V contact, the maximum absolute differences between GPUMD and float64 CPU Ewald force components were 0.074 and 0.076~meV/\AA{} at relative residuals of $10^{-6}$ and $10^{-7}$ (Fig.~\ref{fig:si-gpu}a). For four Cartesian components the maximum central-difference discrepancies were $1.14\times10^{-5}$~eV/\AA{} on the CPU at a $3\times10^{-4}$~\AA{} displacement and $4.70\times10^{-3}$~eV/\AA{} in GPUMD at $3\times10^{-3}$~\AA{}. Switching from PPPM to Ewald changed the force RMS by 0.0198~meV/\AA{} on the fixed interface configuration.

In 100~fs SQE NVE tests on the 2452-atom $1\times 2\times 2$ replicated interface cell at fixed cell and source offsets, the full-energy excursions at 6~V were 30.99, 8.05 and 2.57~meV (0.0126, 0.0033 and 0.0010~meV/atom) for steps of 0.5, 0.25 and 0.125~fs (Fig.~\ref{fig:si-gpu}b). At 0~V they were 31.73, 8.22 and 2.81~meV. The energy includes the kinetic, contact, wire and source terms.

\emph{Regional QEq.} For closed and open structures of two EC--LiC$_6$ contacts, the projected and direct solves agree within $10^{-10}$~$e$ for each regional target. The maximum error in $E_1-E_0$ is $5.93\times10^{-8}$ and $6.62\times10^{-14}$~eV at tolerances of $10^{-4}$ and $10^{-8}$~eV/$e$, respectively, for the verification NEP--QEq model. For the two-state model, analytical force projections on two full-cell ring-opening images at 0 and 6~V differ from central differences by at most $1.21\times10^{-7}$~eV/\AA{} at an $8\times10^{-5}$~\AA{} displacement.

\emph{GPU throughput.} Table~\ref{tab:gpu-speed} reports PPPM MD step times on a single RTX PRO 4500 Blackwell GPU across four periodic replications ($1\times1\times1$ to $1\times4\times2$, 4380 to 35\,040 atoms) of an interface cell at 450~K, NVE, 0.25~fs step and 6~V (100 warmup plus 300 timed steps, median of three repeats with warm starts enabled and a 1000-iteration cap). The short-range NEP comparator disables charging on the same architecture to measure solver overhead. Because learned QEq uses a projected charge-space RMS gradient tolerance of $10^{-4}$~eV/$e$ whereas SQE uses a relative edge-space residual tolerance of $10^{-6}$, the 6.25--8.69$\times$ SQE-to-QEq ratio reflects both solver structure and stopping criteria.

\section{Reference data and potential training}
\label{sec:si-data}

\subsection{DFT, DDEC6 and dataset composition}
\label{sec:si-reference-data}

The reference single points use PAW and PBE in VASP \cite{kresse1996vasp,perdew1996pbe}, with zero-damped D3 (\texttt{IVDW=11}) \cite{grimme2010d3}, a 500~eV cutoff, $\Gamma$-point sampling, Gaussian smearing of 0.05~eV (\texttt{ISMEAR=0}, \texttt{SIGMA=0.05}) and \texttt{EDIFF} of $10^{-5}$~eV. $E_{\rm DFT}$ is VASP's electronic free energy \texttt{TOTEN} at that smearing with the D3 term included. Chargemol uses the corresponding density and atom order for DDEC6 \cite{manz2016ddec6}.

The full E/F export contains 26\,954 records and 25\,217 distinct ordered geometries. The learned NEP E/F pool contains 69\,871 records, including repeated configurations, for 25\,049 unique geometries. Table~\ref{tab:reference-inventory} gives the energy and force (E/F) and DDEC6 subsets. The combined base and fixed sets pool graphite, LiC$_x$, electrolyte and interface geometries.

\begin{table}[htbp]
\centering
\small
\caption{Reference training and validation data. Counts are records unless a geometry split is given. The first five rows give the full 26\,954-record E/F export. A dash indicates that DDEC6 labels are absent from that data subset. Different subsets can contain the same geometry.}
\label{tab:reference-inventory}
\begin{tabularx}{\textwidth}{@{}p{.34\textwidth}rrX@{}}
\toprule
Data subset & E/F & DDEC6 & Use\\
\midrule
Base and fixed subsets & 26\,148 & -- & Mixed physical classes, 25\,446 base and 702 separately retained records\\
MD-sampled cuts & 373 & -- & Coverage of sampled environments\\
NEB images & 211 & -- & Reaction profiles\\
Association geometries & 155 & -- & Targeted association probes\\
Tracker-selected reactions & 67 & -- & Persistent changes in bond connectivity\\
\midrule
Primary charge set & 229 & 229 & 183 train and 46 charge validation geometries\\
Additional interface cuts & 7 & 7 & Separate charge file for the interface SQE fit\\
Targeted reaction cuts, training & 8 & 8 & Five Li-approach images and three rotated PF$_6$ geometries\\
Targeted reaction cuts, validation & 6 & 6 & Three Li--PF$_6$ and three Li-exit images\\
\bottomrule
\end{tabularx}
\end{table}

Of the 46 charge-validation geometries (11\,496 atomic labels), 43 occur in the E/F training set of the background-trained QEq model. We exclude 20 of 2317 E/F test geometries for the interface-trained NEP--SQE because they occur in its charge training data; on the remaining 2297 geometries, the E/F RMSEs are 18.52~meV/atom and 207.6~meV/\AA{}. The EC contact fits use separate charge labels.

\subsection{NEP training}

For production NEP--QEq, 300 epochs use a per-epoch resample of 4000 E/F configurations, a fixed set repeated five times (including 24 close-Li and 18 gallery-exit cuts), and weight decay $5\times10^{-6}$. Residual targets subtract tabulated QEq at $Q_{\rm tot}=0$ and zero offsets (subtraction settings for an earlier base subset are not independently recorded).

The NEP4 models share 6 and 5~\AA{} radial and angular cutoffs, 35 descriptor components, 80 hidden units, \texttt{n\_max 4 4}, \texttt{basis\_size 8 8}, \texttt{l\_max 4 2 1}, and the 1--2~\AA{} Ziegler--Biersack--Littmark (ZBL) interval. Learned QEq reads $\chi_i,J_i$ from the hidden layer. SQE adds the reference charge and contact-conductance parameterization.

Background-trained QEq and interface-trained SQE use batches of eight. The NEP and head learning rates are $(2\times10^{-4},2\times10^{-3})$ and $(10^{-4},10^{-3})$, respectively. Their $(w_E,w_F,w_q)$ are $(10,1,12.40)$ and $(100,1,306.05)$. The losses are mean squared errors in per-atom energies, Cartesian force components and atomic charges. The two-epoch SQE fit adds two relative-energy terms of weight 2.25 each and a targeted charge term of weight 76.51 including PF$_6$ group sums. The two-state model used for the full-cell voltage profiles fits both contacts and common background and reaction data in 120 steps.

For Figs.~5d,e, both variants start from the same background-trained global QEq checkpoint. Each fit uses 80 joint updates on one known contact, including its energies, forces, charge labels and changes relative to the closed-ring image. The other contact is excluded from these updates. This comparison controls the contact training data and initialization. The exclusion applies to the targeted fit; exact matches to the two contacts were not found in the 229-geometry primary DDEC6 set, while complete exclusion from historical background E/F pools was not separately audited.

\subsection{MACE fine-tuning and energy reference}

We used medium MACE-MPA-0 and the \texttt{omol} head of MACE-OMOL-0-extra-large \cite{batatia2025foundation,levine2025omol,macefoundations}. MACE-OMOL-0 was trained on $\omega$B97M-V/def2-TZVPD energies and forces, which include VV10 nonlocal correlation \cite{macefoundations,mardirossian2016wb97mv}. We use its native energies and forces against full PBE-D3, with zero total charge and singlet or doublet multiplicity by electron-count parity. The MPA-0 fine-tune uses full PBE-D3 labels.

The compact MACE-MPA-0 fit in Fig.~3 uses 2806 reference configurations, MACE 0.3.16, 5000 pretraining configurations in a separate head, a 5\% validation split, batches of eight, learning rate 0.005 and E/F weights of 1 and 10 over 45 epochs. Matching up to atom permutation and periodic wrapping found no benchmark geometries in its 2806-configuration reference set.

\section{Active learning and reaction benchmarking}
\label{sec:si-sampling}

\subsection{Extrapolation-driven active learning}

We ranked local NEP environments by D-optimality \cite{podryabinkin2017al,wang2026nepmaker} to select DFT cuts. The close-Li and gallery-exit cuts in Sec.~S2.2 preceded the production trajectory.

\subsection{Reaction-driven active learning}

We grouped persistent connectivity changes in MD and metadynamics by reaction signature. Solvent cuts retain molecules and Li within 3~\AA{} of reacting atoms, with the same environment at both ends. Interface cuts can retain the graphite edge and coordination shell. We labeled the first, highest-energy and last images of model NEB paths. A discrepancy above 0.3~eV triggered resampling, which stopped below 0.2~eV once model maxima changed by less than 0.05~eV between fits.

\subsection{Long-time MD and reaction tracking}

The cell measures $76.64\times22.19\times18.50$~\AA$^3$ and is loaded with 1992 atoms (Fig.~\ref{fig:model-cell}): two 450-atom H-terminated graphite slabs, four LiPF$_6$ ion pairs, 31 EC, 30 DMC and 26 EMC. After the 50~ps equilibration, 31 EC, 23 EMC and 30 DMC remained intact at 0~ns (three EMC molecules had already cleaved or stretched beyond the connectivity cutoff, and one transiently returned to intact connectivity at 1~ps). Each H-terminated graphite slab is subject to its electrode offset. We fixed only the $x$ coordinates of 72 C and 45 H atoms on each outer face. The thermostat relaxation time is 100 steps.

Each segment inherits positions, velocities and atom order from the preceding endpoint. The new Li site maximizes the minimum periodic clearance on a grid near the source face, subject to a clearance above 1.9~\AA{}. Li starts at rest with zero imposed site offset, and integration resumes directly. Coordinates were saved every 1~ps in the first 10~ns and every 2~ps in the continuation.

During the first eight production segments, accumulated numerical errors resulted in net-charge deviations of up to 0.37~$e$. Neutral QEq re-evaluation by direct Ewald on four saved configurations gave atomic-charge RMS differences of $(1.5\text{--}2.5)\times10^{-4}$~$e$ relative to those from the trajectory. After final charge projection was introduced, net-charge deviations in the saved frames remained below $3.6\times10^{-6}$~$e$.

We track atom identities in minimum-image covalent components excluding the electrodes and Li. The C--C, C--H, C--O, H--O, O--O, H--H, F--P and O--P cutoff centers are 1.75, 1.30, 1.70, 1.20, 1.55, 0.90, 2.00 and 1.90~\AA{}. We use 0.15~\AA{} hysteresis and confirm a loss after 6~ps. Sensitivity tests shift the cutoff centers by $\pm0.05$~\AA{}. We count product formulas separately. The 10--30~ns loss fractions use the intact populations at 10~ns (30 EC, 12 EMC and 30 DMC).

\subsection{Reaction-path preparation and metrics}

For EMC ethyl--O cleavage, we tracked the same 15 atoms at 15.986 and 15.988~ns. DFT single points on the corresponding neutral, 129-atom cut use zero source offsets. Li-assisted probes of this linkage were prepared separately.

Figure~4a,b uses a periodic $90.0\times14.76\times17.04$~\AA{} graphite capacitor with 288 carbon atoms per slab and one EC. We translate EC along the slab normal away from the $-3$~V slab across the gap past the midplane and report the minimum atom-to-atom distance to either slab under periodic boundaries. Both solvers use Gaussian Ewald electrostatics with a slab correction. The 6~V source sets $-3$ and $+3$~V on the slabs in increasing $x$, applied to electrode charges in QEq and to wire transfers in SQE. Both offsets are zero in the 0~V calculation.

The 160 benchmark images satisfy the stored \texttt{ISPIN=1} electronic stopping criterion. Two other unpolarized points failed it. Fourteen geometries also have spin-polarized references, while 93 of the benchmark images have odd electron counts. Matching up to atom permutation and periodic wrapping found zero exact benchmark geometries in the 2806-configuration MACE-MPA-0 set, the full 26\,954-record E/F export, or the 27\,025-record NEP training pool (related configurations from active learning or pretraining are not excluded). We average absolute maximum and endpoint errors equally across paths. For forces we average the per-image Cartesian-component RMS error first within paths and then across paths. For independent model NEB calculations we check band forces and endpoint connectivity. Group charges use the same atom indices at fixed coordinates.

\section{Model checkpoints and reproducibility}
\label{sec:si-provenance}

Table~\ref{tab:checkpoints} maps the models to their training targets and tests. The production cell and regional constraints are shown in Fig.~1.

\begin{longtable}{@{}>{\raggedright\arraybackslash}p{.33\textwidth}>{\raggedright\arraybackslash}p{.32\textwidth}>{\raggedright\arraybackslash}p{.29\textwidth}@{}}
\caption{Models, reference data and applications.}\label{tab:checkpoints}\\
\toprule
Model & Fit data and charge scheme & Application\\
\midrule
\endfirsthead
\toprule
Model & Fit data and charge scheme & Application\\
\midrule
\endhead
Production tabulated NEP--QEq &
E/F residuals with targeted Li cuts. Tabulated global QEq in the GPUMD v5.3-based implementation. &
30~ns MD, matched reaction paths and EC contact comparisons.\\
\addlinespace
Background-trained learned NEP--QEq &
Background E/F and primary DDEC6 labels. Learned global QEq. &
Matched reaction paths, polarization and charge comparisons.\\
\addlinespace
Interface-trained NEP--SQE &
Background E/F, DDEC6 labels and targeted interface paths. Learned SQE in GPUMD. &
Matched reaction paths, polarization, EC contacts and GPU numerical checks.\\
\addlinespace
Fixed-parameter global QEq control &
Short-range energy, $\chi$ and $J$ from the interface-trained NEP--SQE. &
Charge-solver comparison on fixed geometries.\\
\addlinespace
Single-contact global and two-state NEP--QEq fits &
One EC contact per fit, from common background-trained QEq weights. &
Open-minus-closed energies on the included and excluded contacts (Figs.~5d,e).\\
\addlinespace
EC-contact-trained two-state NEP--QEq &
Both EC contacts and background configurations. Region-constrained QEq in Python for prescribed states. &
Full-cell diagonal voltage profiles (Fig.~\ref{fig:si-states}).\\
\addlinespace
Verification NEP--QEq model &
Both EC contacts and background E/F and charge data. Learned global model evaluated with regional constraints. &
Projected and direct regional solver comparison.\\
\addlinespace
MACE-OMOL-0 (zero shot) &
Molecular foundation model used without fine-tuning. &
Matched reaction energies.\\
\addlinespace
MACE-MPA-0 (compact E/F fit) &
Compact VASP E/F set, 2806 configurations. &
Matched reaction paths.\\
\bottomrule
\end{longtable}

\begin{table}[htbp]
\centering
\small
\caption{GPU MD throughput with PPPM electrostatics on a single RTX PRO 4500 Blackwell GPU (450~K, NVE, 0.25~fs step, 6~V, 100 warmup + 300 timed steps, median of three repeats). Mean CG iteration counts come from separate profiled runs under identical settings. Learned QEq and interface-trained SQE use different stopping criteria (Sec.~S1.4).}
\label{tab:gpu-speed}
\begin{tabular}{rlrrrr}
\toprule
$N_{\rm atoms}$ & Method & Median (ms/step) & ns/day (0.25~fs) & Slowdown vs NEP & Mean CG iters\\
\midrule
4\,380  & NEP only          &   1.50 & 14.37 &  1.00$\times$ & --\\
4\,380  & Learned QEq       &   8.84 &  2.44 &  5.88$\times$ & 34.6\\
4\,380  & Interface SQE     &  55.29 &  0.39 & 36.78$\times$ & 243.8\\
\addlinespace
8\,760  & NEP only          &   1.76 & 12.25 &  1.00$\times$ & --\\
8\,760  & Learned QEq       &  11.38 &  1.90 &  6.46$\times$ & 38.6\\
8\,760  & Interface SQE     &  83.67 &  0.26 & 47.44$\times$ & 290.8\\
\addlinespace
17\,520 & NEP only          &   2.27 &  9.53 &  1.00$\times$ & --\\
17\,520 & Learned QEq       &  16.74 &  1.29 &  7.38$\times$ & 44.3\\
17\,520 & Interface SQE     & 125.98 &  0.17 & 55.56$\times$ & 359.6\\
\addlinespace
35\,040 & NEP only          &   3.35 &  6.44 &  1.00$\times$ & --\\
35\,040 & Learned QEq       &  27.61 &  0.78 &  8.23$\times$ & 51.2\\
35\,040 & Interface SQE     & 239.83 &  0.09 & 71.53$\times$ & 426.0\\
\bottomrule
\end{tabular}
\end{table}

\clearpage
\section{Supporting figures}

\begin{figure}[!htbp]
\centering
\includegraphics[width=.79\textwidth]{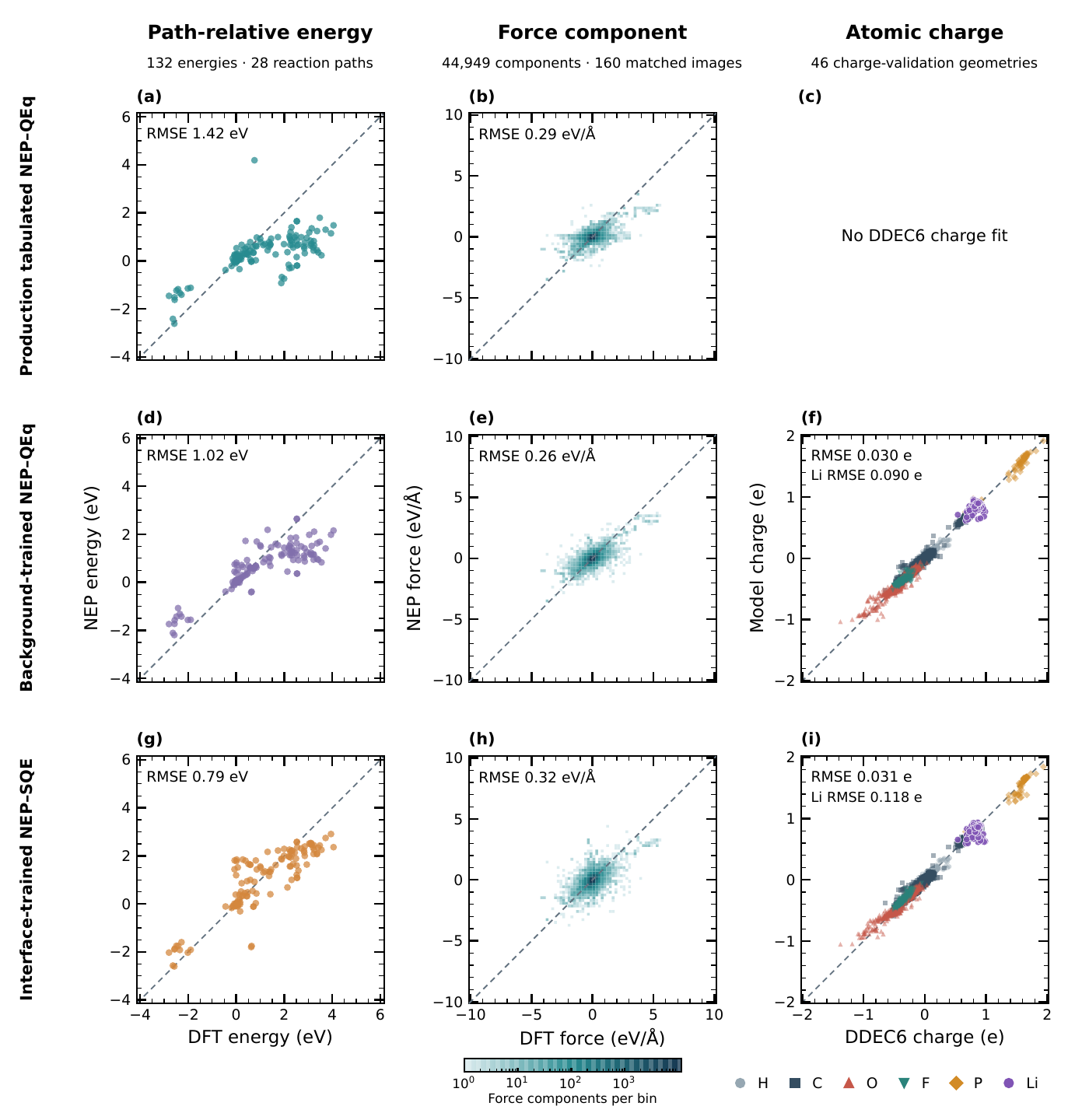}
\caption{\textbf{Accuracy on matched reaction geometries and the DDEC6 charge-validation set.}
\textbf{(a,d,g)} Relative total energies on 28 reaction paths. The 28 initial images defining the energy zero are excluded, leaving 132 relative energies.
\textbf{(b,e,h)} Full Cartesian forces on the 160 PBE-D3 geometries, shown with a common density scale. Energy and force RMSEs pool 132 relative energies and 44,949 Cartesian force components, respectively.
\textbf{(f,i)} Atomic charges on 46 geometries reserved from DDEC6 charge fitting. Sec.~\ref{sec:si-reference-data} gives the overlap with energy and force training. The Li RMSE uses 78 Li atoms.}
\label{fig:si-parity}
\end{figure}

\begin{figure}[!htbp]
\centering
\includegraphics[width=.95\textwidth]{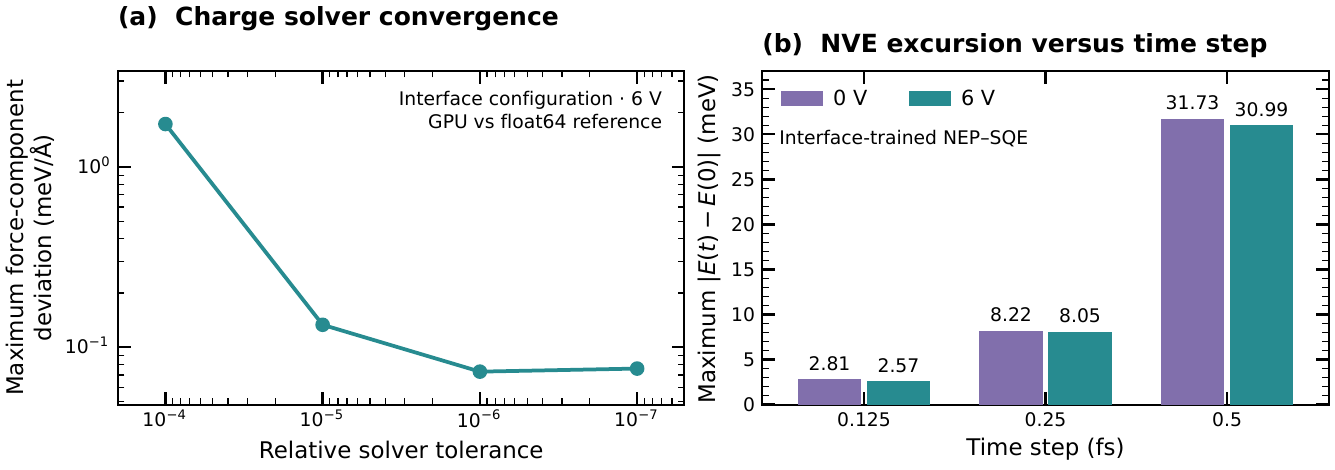}
\caption{\textbf{Numerical verification of the GPU SQE solver.}
\textbf{(a)} Maximum absolute Cartesian force-component difference between GPU and independent float64 CPU evaluations of the interface geometry at 6~V, as a function of the relative charge-solver tolerance.
\textbf{(b)} Maximum full-energy deviation from the initial value in 100~fs NVE runs at 0 and 6~V. Both panels use the interface-trained NEP--SQE. The NVE energy includes the kinetic, contact, wire and source terms.}
\label{fig:si-gpu}
\end{figure}

\begin{figure}[!htbp]
\centering
\includegraphics[width=.94\textwidth]{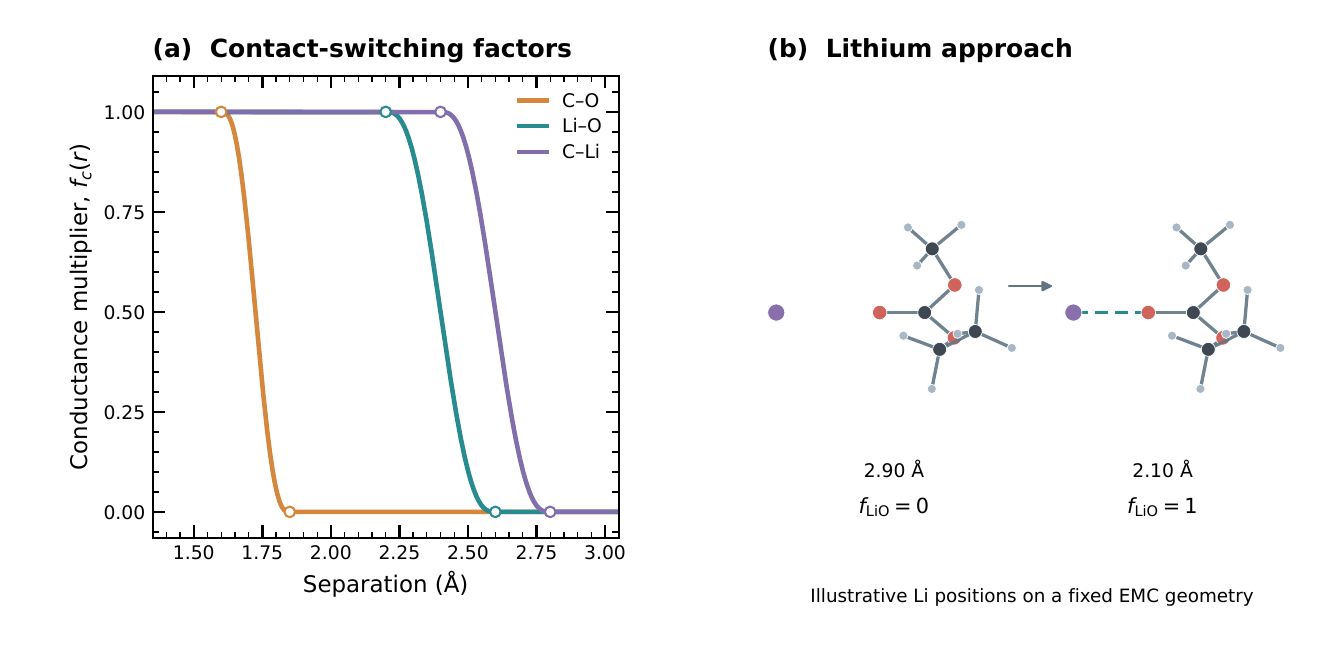}
\caption{\textbf{Distance switching in the SQE contact graph.}
\textbf{(a)} Conductance multipliers for C--O, Li--O and C--Li, with open circles at the onset and cutoff.
\textbf{(b)} Illustrative Li positions on a fixed EMC geometry from reactive MD. The highlighted Li--O edge is absent at 2.90~\AA{} and its multiplier is unity at 2.10~\AA{}. Li is purple, O red, C dark gray and H light gray.}
\label{fig:si-switch}
\end{figure}

\begin{figure}[!htbp]
\centering
\includegraphics[width=\textwidth]{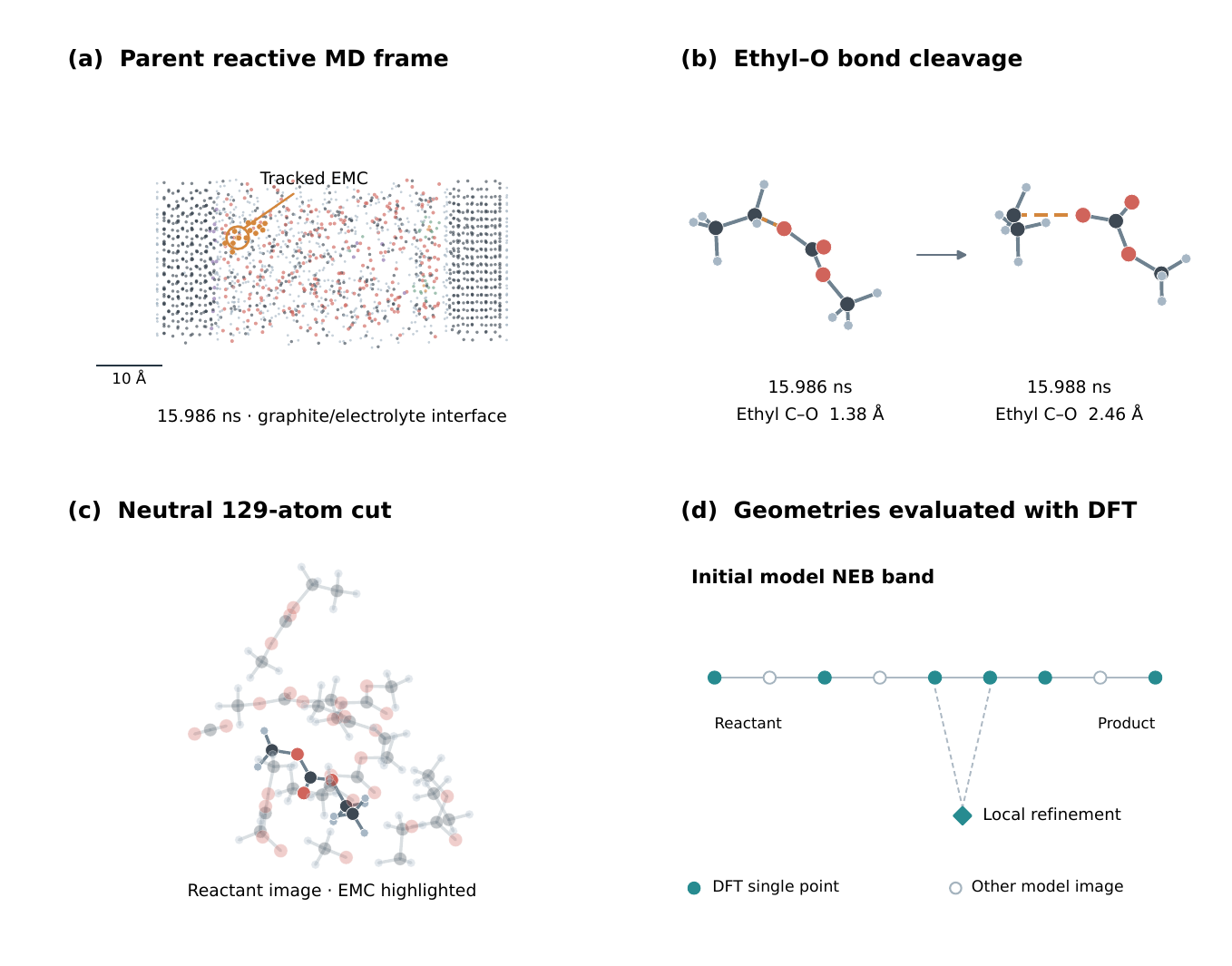}
\caption{\textbf{Construction of the EMC ethyl--O cleavage path.}
\textbf{(a)} The tracked EMC molecule in the graphite--electrolyte interface at 15.986~ns, with the accepting slab at left.
\textbf{(b)} The same 15 atoms in the 15.986 and 15.988~ns frames. The ethyl C--O distance increases from 1.38 to 2.46~\AA{}.
\textbf{(c)} Initial geometry of the corresponding neutral solvent cut (129 atoms, $\mathrm{C}_{33}\mathrm{H}_{67}\mathrm{O}_{29}$), with the EMC atoms highlighted. C is dark gray, O red, and H light gray.
\textbf{(d)} Seven spin-unpolarized PBE-D3 single points. Circles mark six cuts from the initial model NEB band, and the diamond marks one from its local refinement.}
\label{fig:si-emc}
\end{figure}

\begin{figure}[!htbp]
\centering
\includegraphics[width=\textwidth]{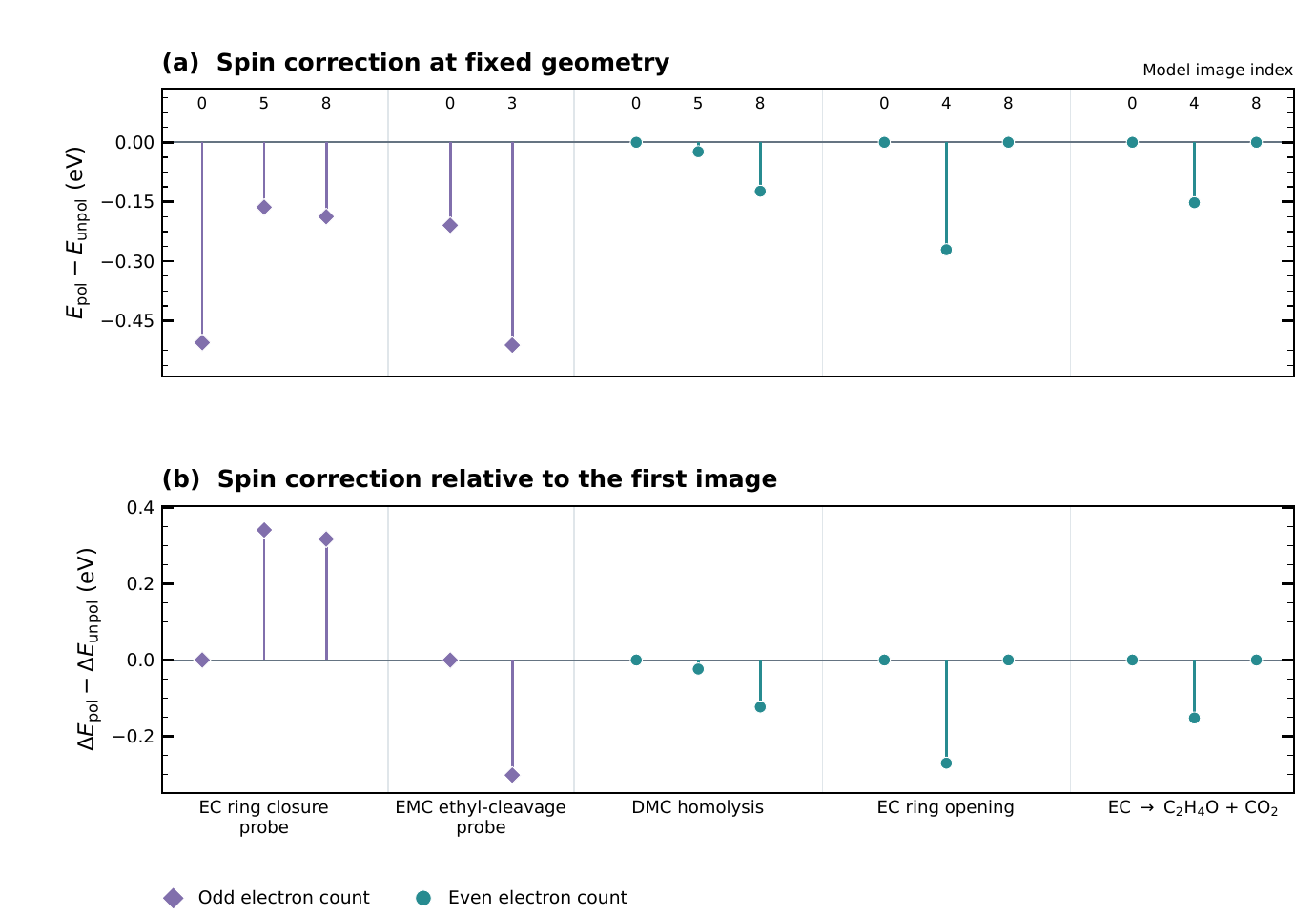}
\caption{\textbf{Sensitivity of selected reaction-path energies to spin polarization.}
\textbf{(a)} Energy differences between spin-polarized and spin-unpolarized PBE-D3 calculations for 14 matched geometries on five paths. Numbers give the model image index within each path.
\textbf{(b)} The differences after subtracting the spin correction of the first image of each path. Colors and symbols indicate the electron-count parity. The pairs compare standard collinear \texttt{ISPIN=2} calculations with \texttt{ISPIN=1}.}
\label{fig:si-spin}
\end{figure}

\begin{figure}[!htbp]
\centering
\includegraphics[width=.90\textwidth]{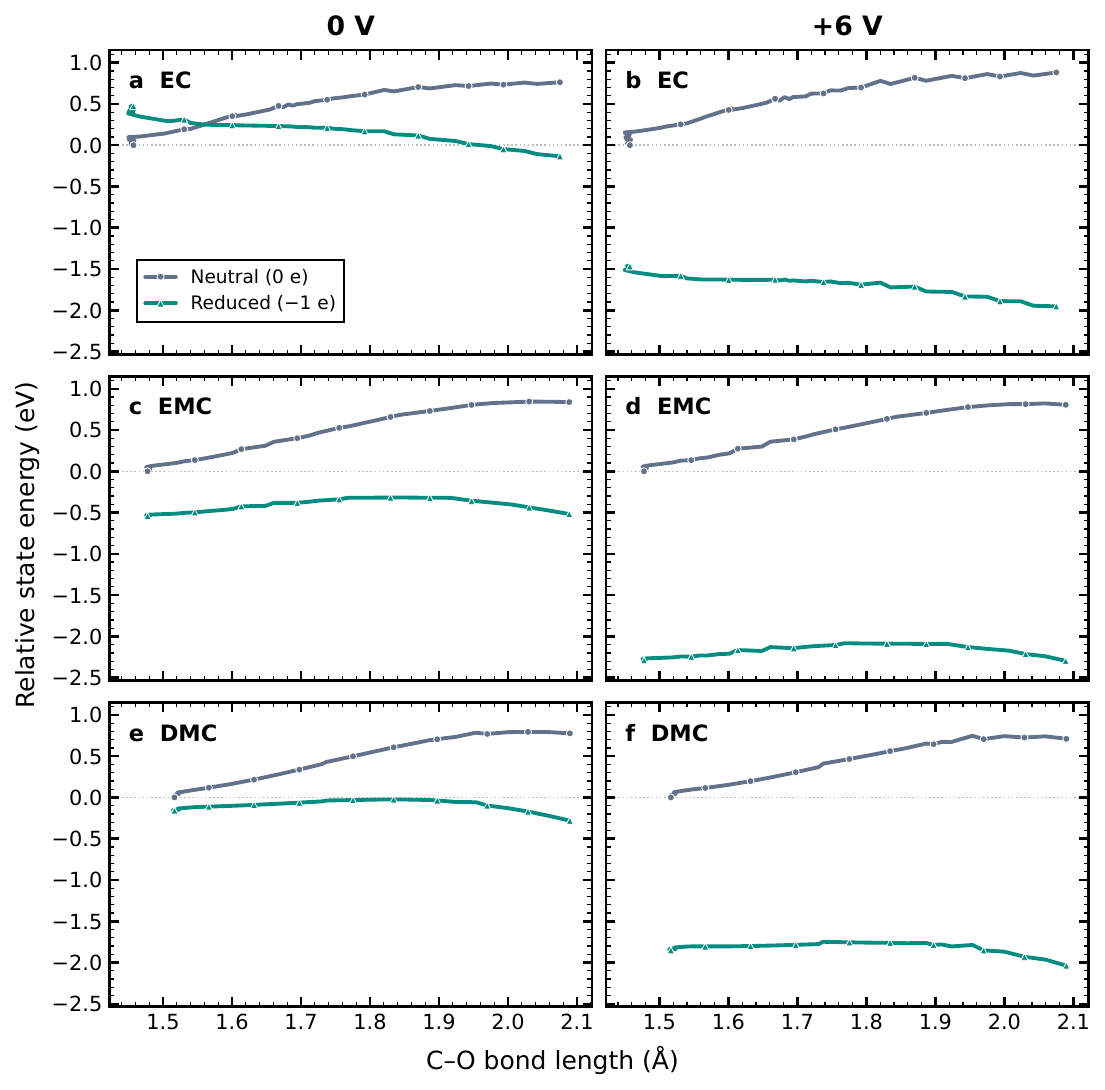}
\caption{\textbf{Model energies of prescribed carbonate charge states.}
Diagonal energies of the EC-contact-trained two-state NEP--QEq along fixed full-cell paths for EC, EMC and DMC at imposed differences of 0 and 6~V. Both electrodes make up the donor region. The reaction coordinate is the ring C--O distance in EC and the methyl C--O distance in EMC and DMC. Each panel uses the neutral intact geometry as its reference. The reduced molecule carries $-e$ with a compensating change on the donor.}
\label{fig:si-states}
\end{figure}

\clearpage

\end{document}